\documentclass[epj,nopacs]{epjpaper}
\usepackage{graphicx}
\usepackage{amsmath,amssymb}
\usepackage{microtype}
\usepackage[hidelinks]{hyperref}

\newcommand{\ISCO}{\mathrm{ISCO}}
\newcommand{\MBO}{\mathrm{MBO}}
\newcommand{\rp}{r_{\rm p}}
\newcommand{\ra}{r_{\rm a}}
\newcommand{\rst}{r_{\rm st}}
\newcommand{\rus}{r_{\rm us}}
\newcommand{\Veff}{V_{\rm eff}}

\begin{document}
\title{Gravitational waveforms from periodic orbits\\around Kerr black holes}
\titlerunning{Gravitational waveforms from Kerr periodic orbits}
\author{Yi-Han Huang\inst{1} \and
Sen Guo\inst{1} \and
Yu Liang\inst{2} \and
Lin Wen\inst{1} \and
Kai Lin\inst{3,4}}
\authorrunning{Y.-H. Huang et al.}
\institute{College of Physics and Electronic Engineering, Chongqing Normal University, Chongqing 401331, People's Republic of China
\and
School of Big Data and Artificial Intelligence, Fuyang University of Technology, Fuyang 236000, People's Republic of China
\and
Universidade Federal de Campina Grande, Campina Grande, PB, Brasil
\and
Instituto de F\'isica, Universidade de S\~ao Paulo, S\~ao Paulo, Brasil}
\date{Received: date / Revised version: date}
\abstract{We study how black hole spin modifies conservative Kerr periodic orbits and their gravitational-wave signatures using a semi-relativistic quadrupole prescription. For the equatorial $(1,2,0)$ family, increasing the signed spin from $-0.5$ to $+0.5$ contracts the apastron when the angular momentum lies midway between the values for the innermost stable and marginally bound circular orbits, but expands it at fixed specific energy $e=0.97$. The periastron contracts in both sequences. The peak frequency of the projected plus-polarized strain spectrum shifts mainly through the closure period in the first comparison and the harmonic index in the second. After refitting mass, the orbital parameter, amplitude, and physical phases, Schwarzschild templates reproduce four finite-window equatorial Kerr signals with LISA-weighted residual norms below $0.34$, compared with a unit-residual benchmark, for $M=10^6M_\odot$, $\mu/M=10^{-5}$, and $D_L=200$~Mpc, demonstrating a strong spin--orbit degeneracy within this model. A first-order inclination extension adds nodal-precession sidebands that weaken local parameter correlations. Longer observations strengthen this frequency information, but can also increase the impact of finite-inclination waveform errors relative to formal Fisher uncertainties. In noiseless recovery at fixed viewing geometry, we fit quadrupole signals from full inclined geodesics using templates expanded to first order in inclination. At a nominal inclination of $10^\circ$, absolute spin shifts remain below $0.15$ times the first-order Fisher uncertainty evaluated at the injected parameters; at $30^\circ$, they reach $2.3$--$3.5$ times this uncertainty over the longest tested windows. A one-day relativistic equatorial Fast EMRI Waveforms (FEW) benchmark with separate LISA and Taiji time-delay-interferometry responses indicates weaker local spin degeneracy with adiabatic evolution, even with the reduced mass free. At the tested frozen-model fits, differences between FEW waveforms and those assembled from direct Teukolsky amplitudes remain comparable to the fitted residuals.}
\maketitle
\begingroup
\renewcommand{\thefootnote}{\ensuremath{\star}}
\footnotetext[1]{\fontsize{8}{9.5}\selectfont\mbox{Corresponding author. \href{mailto:sguophys@126.com}{sguophys@126.com}, \href{mailto:wlqx@cqnu.edu.cn}{wlqx@cqnu.edu.cn}}}
\endgroup

\section{Introduction}
\label{sec:intro}
\par
Space-based gravitational-wave observatories, including LISA \cite{Colpi2024LISADefinition}, Taiji \cite{Taiji2017}, and TianQin \cite{TianQin2016}, are designed to observe sources in the millihertz band. Extreme mass-ratio inspirals (EMRIs), in which a stellar-mass compact object orbits a massive black hole, are among their important targets \cite{Babak2017LISA,AmaroSeoane2018}. The small mass ratio allows the orbital motion to probe the central geometry over many cycles \cite{BarackPound2019}. Parameter forecasts demonstrate the potential to measure black hole spin, although the achievable precision depends on the source, waveform model, observation time, and parameter correlations \cite{BarackCutler2004,Burke2020,Piovano2021,Khalvati2025}. These observations can also test strong-field gravity and the nature of compact objects \cite{Berti2015,CardosoPani2019,Barausse2020}.

Accurate inference requires a careful treatment of radiation reaction and waveform systematics. Second-order self-force calculations have produced binding energies and waveforms for quasicircular systems on a Schwarzschild background \cite{Pound2020,Wardell2023,MillerPound2021}, while efficient waveform models have extended the range of practical EMRI data-analysis studies \cite{Chua2021,Katz2021,Isoyama2022}. More recent relativistic models cover eccentric equatorial inspirals into rapidly spinning black holes and assess the systematic errors of approximate waveforms \cite{ChapmanBird2025}. A complementary diagnostic approach is to study periodic geodesics with dissipation neglected. For equatorial Kerr motion, a rational ratio of the azimuthal and radial frequencies yields a closed orbit, classified by the integers $(z,w,v)$ through $q=w+v/z$ \cite{LevinPerezGiz2008}. The resulting zoom--whirl motion connects the orbital geometry to a periodic waveform and its discrete harmonic spectrum \cite{GlampedakisKennefick2002a,PretoriusKhurana2007}. In evolving systems, radial--polar resonances can affect the inspiral \cite{FlanaganHinderer2012}, and resonant structures in nonintegrable geometries have also been investigated \cite{DestounisKokkotas2021}. Our main analysis isolates the spin dependence of conservative orbital and spectral structure, while a short equatorial adiabatic benchmark subsequently tests the role of dissipative evolution.

Precessing and periodic trajectories have been studied in Kerr, charged, hairy, and modified-gravity spacetimes \cite{Bambhaniya2021,LinDeng2023,YaoLi2023,Azreg2020,LiKuangSang2024,QiKuang2024,ChanLim2025}. Calculations of their gravitational radiation illustrate how changes in the background parameters modify the orbit and waveform \cite{TuZhuWang2023,Junior2024,Yang2025QC,Zhao2025}. Dark-matter environments can also alter orbital evolution and gravitational radiation \cite{Dai2024,Rahman2024,HaroonZhu2025,Alloqulov2025}, while waveform studies have examined constraints on specified deviations from general relativity \cite{Liang2023,Kumar2024,Xia2025KR}. These approaches complement spacetime mapping through multipole moments \cite{Ryan1995}, bumpy or quasi-Kerr geometries \cite{CollinsHughes2004,GlampedakisBabak2006}, and off-Kerr parameter estimates \cite{BarackCutler2007}. Rotating extensions have also been explored: the Kerr--MOG study of ref.~\cite{Qiao2025KerrMOG}, for example, discusses waveform confusion and the role of radiation reaction in reducing it. These studies motivate a careful distinction between changes due to the comparison conditions and changes attributed to the spacetime. For example, the periodic-orbit waveform comparison in ref.~\cite{TuZhuWang2023} fixes the fractional position of the angular momentum between its innermost stable and marginally bound circular-orbit values.

The Kerr spacetime \cite{Kerr1963} provides a reference for examining this dependence and the role of spin, which is also relevant to electromagnetic observations of accreting black holes \cite{Reynolds2021}. Its geodesic integrability \cite{Carter1968} permits controlled comparisons of periodic families. The angular-momentum bounds change with spin, so fixing the fractional position within this interval does not fix the conserved angular momentum. A comparison at fixed specific energy can consequently exhibit a different geometric trend. Moreover, a visible difference between two waveforms at fixed orbital labels does not establish an independent spin constraint once the mass and orbital parameters are allowed to vary. A Kerr comparison can therefore help distinguish the effects of the chosen orbital constraints and parameter correlations from those attributed to changes in the spacetime.

In this paper, we investigate how black hole spin modifies conservative equatorial periodic orbits in Kerr spacetime and their gravitational-wave signatures. We compare explicitly specified orbital families and construct the radiation using a semi-relativistic quadrupole prescription. For the $(1,2,0)$ equatorial family, finite-window matching and Fisher calculations examine the spin--orbit degeneracy within a common topology. Local quadrupole fluxes provide frequency-drift timescale estimates for this conservative baseline. We then study the additional frequency information supplied by inclined motion. Fitting quadrupole signals generated from full inclined geodesics with templates expanded to first order in inclination tests the accuracy of this approximation through noiseless parameter recovery. By varying the observation window, we examine the information gained from relative-phase accumulation and the importance of finite-inclination waveform bias relative to the formal Fisher uncertainties. Finally, a relativistic equatorial benchmark using Fast EMRI Waveforms (FEW) compares the radiation prescriptions and tests the effect of adiabatic evolution on local spin degeneracy. We combine FEW source waveforms with separate LISA and Taiji time-delay-interferometry (TDI) responses for a one-day observation in a specified design-orbit geometry. Local fits at fixed spin assess the frozen and evolving cases, and direct Teukolsky amplitudes provide waveform checks at selected frozen-model fits.

The paper is organized as follows. In section~\ref{sec:geodesics}, we present the equatorial geodesic equations, periodic-orbit classification, and spin dependence across comparison families. In section~\ref{sec:gw}, we discuss the waveforms, spectra, observation-time estimates, parameter degeneracies, inclined extension, and relativistic equatorial benchmark. The conclusions are given in section~\ref{sec:conclusions}.

\section{Equatorial geodesics and periodic orbits in the Kerr spacetime}
\label{sec:geodesics}
\par
In section~\ref{sec:kinematics}, we reduce equatorial motion to a radial problem and introduce a turning-point energy for describing the radial boundaries. In section~\ref{sec:taxonomy}, we delimit the bound orbits, derive the range of the frequency ratio from the epicyclic structure of the circular orbits, and classify the closed orbits.

\subsection{Radial motion and the turning-point energy}
\label{sec:kinematics}
\par
In Boyer--Lindquist coordinates, the Kerr metric takes the form \cite{Kerr1963,BoyerLindquist1967}
\begin{equation}
  \begin{aligned}
    \mathrm{d}s^{2}&=-\Bigl(1-\frac{2r}{\Sigma}\Bigr)\mathrm{d}t^{2}
  -\frac{4ar\sin^{2}\theta}{\Sigma}\,\mathrm{d}t\,\mathrm{d}\varphi
   \\
    &\quad {}+\frac{\Sigma}{\Delta}\mathrm{d}r^{2}+\Sigma\,\mathrm{d}\theta^{2}
   \\
    &\quad {}+\Bigl(r^{2}+a^{2}+\frac{2a^{2}r\sin^{2}\theta}{\Sigma}\Bigr)\sin^{2}\theta\,
  \mathrm{d}\varphi^{2},
  \end{aligned}
  \label{eq:kerr}
\end{equation}
with $\Sigma=r^{2}+a^{2}\cos^{2}\theta$ and $\Delta=r^{2}-2r+a^{2}$, whose roots $r_{\pm}=1\pm\sqrt{1-a^{2}}$ are the horizons. The ergosurface $g_{tt}=0$ meets the equator at $r=2$ for every $a$. The metric depends on $\theta$ only through $\sin^{2}\theta$ and $\cos^{2}\theta$, so $\Gamma^{\theta}{}_{\mu\nu}\propto\partial_{\theta}g_{\mu\nu}$ vanishes at $\theta=\pi/2$ for $\mu,\nu\neq\theta$. The equatorial plane is therefore totally geodesic, the Carter constant vanishes on it \cite{Carter1968}, and energy and angular momentum suffice to integrate the motion. On the plane
\begin{equation}
  \begin{gathered}
    g_{tt}=-\Bigl(1-\frac{2}{r}\Bigr),\quad
  g_{t\varphi}=-\frac{2a}{r}, \\
  g_{\varphi\varphi}=\frac{r^{3}+a^{2}r+2a^{2}}{r},\quad
  g_{rr}=\frac{r^{2}}{\Delta},
  \end{gathered}
  \label{eq:kerr-eq}
\end{equation}
and $g_{t\varphi}^{2}-g_{tt}\,g_{\varphi\varphi}=\Delta$. Rotation enters the dynamics through two local quantities. A zero-angular-momentum observer (ZAMO) \cite{Bardeen1972} is carried round by the dragged frame at angular velocity $\omega$, and its proper time runs at the rate $N$ (the lapse) relative to $t$:
\begin{equation}
  \begin{aligned}
    \omega&=-\frac{g_{t\varphi}}{g_{\varphi\varphi}}=\frac{2a}{r^{3}+a^{2}r+2a^{2}}, \\
    N&=\bigl(-g^{tt}\bigr)^{-1/2}=\sqrt{\frac{\Delta}{g_{\varphi\varphi}}} ,
  \end{aligned}
  \label{eq:zamo}
\end{equation}
so that $\mathrm{d}s^{2}=-N^{2}\mathrm{d}t^{2}+g_{\varphi\varphi}(\mathrm{d}\varphi -\omega\,\mathrm{d}t)^{2}+g_{rr}\mathrm{d}r^{2}$ on the plane. The dragging rate falls off as $2a/r^{3}$ and reaches $\Omega_{\rm H}=a/(2r_{+})$ on the horizon, where $N=0$.

The Killing vectors give the conserved energy $e=-u_{t}$ and angular momentum $L=u_{\varphi}$. Because $g_{t\varphi}\neq 0$, each conserved quantity depends on both $\dot t$ and $\dot\varphi$. Inverting this $2\times 2$ system, whose determinant is $\Delta$, gives
\begin{equation}
  \begin{aligned}
    \dot t&=\frac{g_{\varphi\varphi}e+g_{t\varphi}L}{\Delta}
        =\frac{(r^{3}+a^{2}r+2a^{2})\,e-2aL}{r\Delta}, \\
    \dot\varphi&=-\frac{g_{t\varphi}e+g_{tt}L}{\Delta}
        =\frac{2ae+(r-2)L}{r\Delta},
  \end{aligned}
  \label{eq:tdot-phidot}
\end{equation}
with overdots denoting $\mathrm{d}/\mathrm{d}\tau$. Both rates contain terms odd in $a$, so the azimuth advances even at $L=0$ and the coordinate period of an orbit changes under $L\to-L$. In ZAMO variables \eqref{eq:tdot-phidot} reads $\dot t=(e-\omega L)/N^{2}$ and $\dot\varphi-\omega\dot t=L/g_{\varphi\varphi}$: the ZAMO measures the local energy $E_{\rm loc}=N\dot t=(e-\omega L)/N$ and the azimuthal momentum $L/\sqrt{g_{\varphi\varphi}}$. The normalization $u\cdot u=-1$ is then the local energy budget $E_{\rm loc}^{2}=1+L^{2}/g_{\varphi\varphi}+g_{rr}\dot r^{2}$, i.e.
\begin{equation}
  \dot r^{2}=\frac{g_{\varphi\varphi}}{r^{2}}\,(e-\omega L)^{2}
  -\frac{\Delta}{r^{2}}\Bigl(1+\frac{L^{2}}{g_{\varphi\varphi}}\Bigr),
  \label{eq:Rzamo}
\end{equation}
which with \eqref{eq:kerr-eq} and \eqref{eq:zamo} becomes
\begin{equation}
  \begin{aligned}
    \dot r^{2}=R(r;e,L,a)&=e^{2}-1+\frac{2}{r}
   \\
    &\quad {}-\frac{L^{2}-a^{2}(e^{2}-1)}{r^{2}}+\frac{2(L-ae)^{2}}{r^{3}} .
  \end{aligned}
  \label{eq:R}
\end{equation}
The same function follows from separating the Hamilton--Jacobi equation with vanishing Carter constant \cite{Carter1968}, and at $a=0$ it reduces to $e^{2}-(1-2/r)(1+L^{2}/r^{2})$. Since $R$ depends on $a$ and $L$ only through $a^{2}$, $L^{2}$, and $aL$,
\begin{equation}
  R(r;e,L,a)=R(r;e,-L,-a) ,
  \label{eq:parity}
\end{equation}
Simultaneously reversing $a$ and $L$ reverses the azimuthal orientation while preserving the radial motion and the sign of $aL$. We therefore take $L>0$ and use the sign of $a$ to distinguish prograde from retrograde orbits.

Equation \eqref{eq:R} is quadratic in $e$, with coefficients that depend on $r$. Thus, at nonzero spin the radial problem cannot in general be written as an energy-independent additive potential. We use its future-directed turning-point root to describe the accessible radial intervals. The upper root of $R=0$,
\begin{equation}
  \begin{aligned}
    e_{\rm turn}(r;L,a)
  &=\omega L+N\sqrt{1+\frac{L^{2}}{g_{\varphi\varphi}}}
   \\
    &=\frac{-g_{t\varphi}L+\sqrt{\Delta\,\bigl(g_{\varphi\varphi}+L^{2}\bigr)}}
  {g_{\varphi\varphi}} ,
  \end{aligned}
  \label{eq:eturn}
\end{equation}
is the energy at which $r$ is a turning point. It generalizes $\sqrt{\Veff}$, to which it reduces when $g_{t\varphi}=0$, and is sometimes called the Kerr effective potential
\cite{Bardeen1972}. Its two terms have a direct meaning: $N\sqrt{1+L^{2}/g_{\varphi\varphi}}$ is the redshifted energy of a particle with no radial motion relative to the ZAMO, and $\omega L$ is the energy of co-rotation with the dragged frame. The latter is odd in $a$ and in $L$, which is why prograde and retrograde barriers differ. With $\Delta$ read as $g_{t\varphi}^{2}-g_{tt}g_{\varphi\varphi}$, \eqref{eq:eturn} also holds in a stationary axisymmetric spacetime with a reflection-symmetric equatorial plane, provided the metric has no mixed terms between the $(t,\varphi)$ and $(r,\theta)$ coordinate blocks. For future-directed motion outside the horizon, $\partial_e R=2\Delta\dot t/r^2>0$, so the accessible region satisfies $e\ge e_{\rm turn}$. At infinity $e_{\rm turn}\to1$, whereas at the horizon $e_{\rm turn}\to\Omega_{\rm H}L$. These limits and the two circular extrema determine the radial boundaries used below.

\begin{figure*}[!tp]
  \centering
  \includegraphics[width=0.80\linewidth]{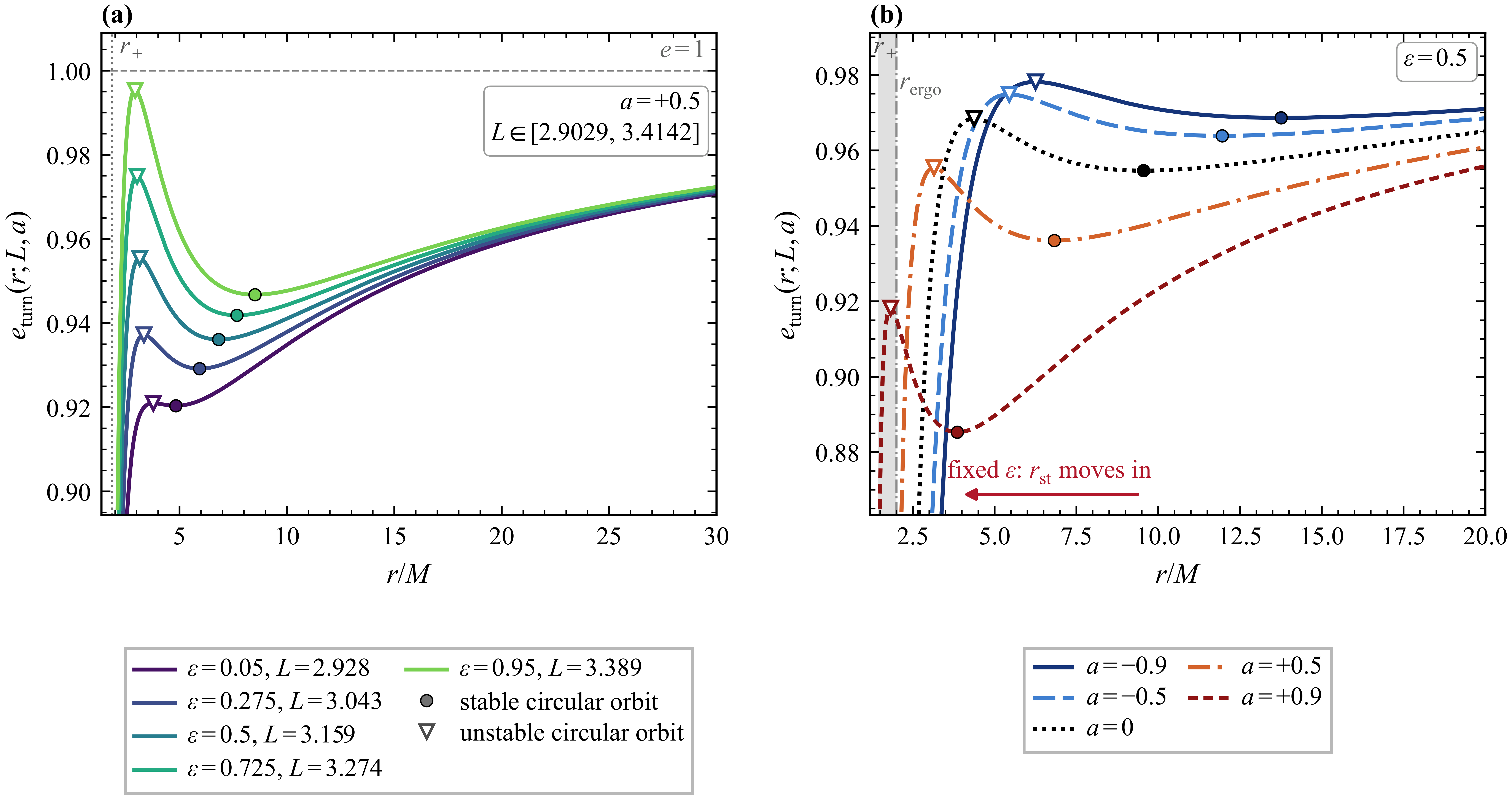}
  \caption{Turning-point energy \eqref{eq:eturn}. Its extrema are the circular orbits:
  triangles mark the unstable radius $\rus$, the separatrix of the periodic-orbit family,
  and circles the stable radius $\rst$. (a) $a=+0.5$, with $L$ stepped through
  $[L_{\ISCO},L_{\MBO}]$ by the fractional coordinate \eqref{eq:eps}; the barrier top
  rises from $0.92098$ at $\varepsilon=0.05$ to $0.99535$ at $\varepsilon=0.95$ and
  reaches $e=1$ at $\varepsilon=1$. (b) $\varepsilon=0.5$ for five spins; the gray band
  marks $r_{+}$, which depends on $|a|$ only, and the dash-dotted line the equatorial
  ergosurface. The well bottom moves inward from $13.76$ to $3.86$ along the fixed-$\varepsilon$
  sequence. For the step $a:0\to+0.9$, the fixed-$L=3.7321$ contribution is an outward
  displacement of $2.37$, while the change associated with the angular-momentum window
  is $-8.06$, giving a net displacement of $-5.70$.}
  \label{fig:potential}
\end{figure*}

Implicit differentiation gives $\mathrm{d}e_{\rm turn}/\mathrm{d}r=-\partial_rR/\partial_eR$. Since $\partial_eR>0$, its extrema satisfy $R=\partial_rR=0$ and are circular
orbits. Since $r^{3}R$ is a cubic with leading coefficient $e^{2}-1<0$, a bound energy between the two extremal values of $e_{\rm turn}$ gives three turning points $r_{1}<\rp<\ra$: the bound oscillation fills $[\rp,\ra]$ and is separated by a forbidden interval from the inner radial branch (figure~\ref{fig:potential}). The latter is physical only where the future-directed condition also holds.
Solving $R=\partial_{r}R=0$ gives the Bardeen--Press--Teukolsky expressions \cite{Bardeen1972}, which with a signed spin read
\begin{equation}
  \begin{aligned}
    e_{\rm c}(r)&=\frac{r^{3/2}-2r^{1/2}+a}{r^{3/4}\bigl(r^{3/2}-3r^{1/2}+2a\bigr)^{1/2}}, \\
    L_{\rm c}(r)&=\frac{r^{2}-2ar^{1/2}+a^{2}}{r^{3/4}\bigl(r^{3/2}-3r^{1/2}+2a\bigr)^{1/2}} .
  \end{aligned}
  \label{eq:BPT}
\end{equation}
Their radicand vanishes at the photon ring, the largest root of $u^{3}-3u+2a=0$ with $u=\sqrt r$. Adding $\partial_{r}^{2}R=0$, which makes the radius a triple root of $R$, gives the innermost stable circular orbit as the root of $r^{2}-6r+8a\sqrt r-3a^{2}=0$ outside the photon ring, and $e_{\rm c}=1$ gives the marginally bound orbit. All three have closed forms,
\begin{align}
  r_{\rm ph}&=2\Bigl[1+\cos\Bigl(\tfrac{2}{3}\arccos(-a)\Bigr)\Bigr] ,
  \label{eq:photon}\\
  r_{\ISCO}&=3+Z_{2}-\operatorname{sgn}(a)\sqrt{(3-Z_{1})(3+Z_{1}+2Z_{2})} ,
  \label{eq:isco}\\
  r_{\MBO}&=2-a+2\sqrt{1-a} ,
  \qquad
  L_{\MBO}=2\bigl(1+\sqrt{1-a}\bigr) ,
  \label{eq:mbo}
\end{align}
with $Z_{1}=1+(1-a^{2})^{1/3}[(1+a)^{1/3}+(1-a)^{1/3}]$ and $Z_{2}=\sqrt{3a^{2}+Z_{1}^{2}}$ (table~\ref{tab:radii}). The ordering $r_{+}<r_{\rm ph}<r_{\MBO}<r_{\ISCO}$ holds for all $|a|<1$.
\begin{table*}[!tp]
\centering
\caption{Characteristic radii and circular-orbit constants from
  \eqref{eq:BPT}--\eqref{eq:mbo}. Only the horizon is symmetric under $a\to-a$: prograde
  and retrograde motion are distinct sectors rather than mirror images.}
  \label{tab:radii}
\begin{tabular}{rccccccc}
  \hline\hline
  $a$ & $r_{+}$ & $r_{\rm ph}$ & $r_{\ISCO}$ & $L_{\ISCO}$ & $e_{\ISCO}$
      & $r_{\MBO}$ & $L_{\MBO}$ \\
  \hline
  $-0.9$ & $1.4359$ & $3.9103$ & $8.7174$ & $4.1681$ & $0.96100$ & $5.6568$ & $4.7568$\\
  $-0.5$ & $1.8660$ & $3.5321$ & $7.5546$ & $3.8842$ & $0.95486$ & $4.9495$ & $4.4495$\\
  $ 0.0$ & $2.0000$ & $3.0000$ & $6.0000$ & $3.4641$ & $0.94281$ & $4.0000$ & $4.0000$\\
  $+0.5$ & $1.8660$ & $2.3473$ & $4.2330$ & $2.9029$ & $0.91788$ & $2.9142$ & $3.4142$\\
  $+0.9$ & $1.4359$ & $1.5579$ & $2.3209$ & $2.0998$ & $0.84425$ & $1.7325$ & $2.6325$\\
  \hline\hline
  \end{tabular}
\end{table*}

The ISCO polynomial also shapes both circular branches. With $u=\sqrt r$, $s=u^{3}-3u+2a$ and $\Pi(u)=u^{4}-6u^{2}+8au-3a^{2}$ (the ISCO polynomial in $u$), differentiating \eqref{eq:BPT} gives
\begin{equation}
  \frac{\mathrm{d}L_{\rm c}}{\mathrm{d}r}
  =\frac{(u^{3}+a)\,\Pi(u)}{2u^{7/2}s^{3/2}},
  \qquad
  \frac{\mathrm{d}e_{\rm c}}{\mathrm{d}u}=\frac{\Pi(u)}{u^{5/2}s^{3/2}} .
  \label{eq:dLdr}
\end{equation}
Outside the photon ring $s>0$, and $u^{3}+a$, equal to $3u-a>0$ on the ring, grows outward, so
\begin{equation}
  \operatorname{sign}\frac{\mathrm{d}L_{\rm c}}{\mathrm{d}r}
  =\operatorname{sign}\frac{\mathrm{d}e_{\rm c}}{\mathrm{d}r}
  =\operatorname{sign}\bigl(r^{2}-6r+8a\sqrt{r}-3a^{2}\bigr) .
  \label{eq:signdL}
\end{equation}

\subsection{The bound sector and the periodic-orbit taxonomy}
\label{sec:taxonomy}
\par
The two-branch structure gives the existence criterion at once: bound oscillating motion exists if and only if
\begin{equation}
  L>L_{\ISCO}
  \quad\text{and}\quad
  e_{\rm c}(\rst)<e<\min\bigl\{1,\,e_{\rm c}(\rus)\bigr\} ,
  \label{eq:existence}
\end{equation}
with $\rus$ and $\rst$ the two roots of $L_{\rm c}(r)=L$. At the lower edge $\rp=\ra$ and the orbit is circular. For $L_{\ISCO}<L<L_{\MBO}$, the upper edge has $r_1=\rp$ and is a homoclinic separatrix with finite apastron \cite{GlampedakisKennefick2002a,LevinPerezGiz2009}. It approaches the unstable circular orbit asymptotically. Within $L>L_{\ISCO}$,
\begin{equation}
  \begin{aligned}
    L<L_{\MBO}
  &\iff e_{\rm c}(\rus)<1
   \\
    &\iff \text{the homoclinic apastron is finite} .
  \end{aligned}
  \label{eq:truncation}
\end{equation}
At $L=L_{\MBO}$, the upper boundary is the marginally bound limit $e=1$, with $\ra\to\infty$ and a double root at $r_{\MBO}$. For $L>L_{\MBO}$, the upper boundary is instead a parabolic orbit at $e=1$ without that double root, and $q$ has a finite upper limit. At $a=0$ this limit is approximately $0.48$, $0.23$, and $0.11$ for $L/L_{\MBO}=1.05$, $1.2$, and $1.5$. We therefore select $L\le L_{\MBO}$, where the fixed-$L$ sequences can reach arbitrarily large $q$.  For the five spins from $-0.9$ to $+0.9$ in table~\ref{tab:radii}, the retained fraction of the full bound region is $5.39\%$--$8.65\%$. These are geometric areas in the uniform measure $\mathrm{d}L\,\mathrm{d}e$. The total area is finite because its tail along the stable branch falls as $1/(4r^{3/2})$.

The truncation closes the sector with a vertical segment that joins the end of the unstable branch, the marginally bound orbit, to the closure point on the stable branch, $r_{\star}>r_{\ISCO}$ with $L_{\rm c}(r_{\star})=L_{\MBO}$. Both radii carry the same $L$ because $L_{\rm c}$ takes every value above its minimum twice. Squaring $L_{\rm c}(r)=L_{\MBO}$ with $u=\sqrt r$ and $b=\sqrt{1-a}$ gives the octic
\begin{equation}
  \bigl(u^{4}-2au+a^{2}\bigr)^{2}=L_{\MBO}^{2}\,u^{3}\bigl(u^{3}-3u+2a\bigr) ,
  \label{eq:octic}
\end{equation}
of which $u=1+b$, corresponding to $r_{\MBO}$, is a root. The stable-branch solution $r_{\star}$ is obtained numerically and checked in the original circular-orbit equation. At $a=0$ the polynomial has the factor
$r^{2}-16r+48$ and
\begin{equation}
  \begin{gathered}
    r_{\star}(0)=12, \\
    e_{\star}(0)\equiv e_{\rm c}\bigl(r_{\star}(0)\bigr)=\sqrt{25/27}=0.9622504486 .
  \end{gathered}
  \label{eq:rstar0}
\end{equation}

One feature of the sector has no static counterpart. The infimum of the periastron over the sector is $r_{\MBO}$, so bound orbits enter the equatorial ergoregion exactly when $r_{\MBO}<2$, that is, when
\begin{equation}
  a>2\sqrt{2}-2\simeq0.8284 ;
  \label{eq:ergo-threshold}
\end{equation}
they occupy $10.4\%$, $40.0\%$, and $79.3\%$ of the area of the sector in the $(L,e)$ plane at $a=0.9$, $0.95$, and $0.99$, and for $a>2\sqrt2/3\simeq0.9428$ the innermost stable circular orbit itself lies inside $r=2$. Since these orbits have $aL>0$, both terms of \eqref{eq:eturn} are positive outside the horizon; their entry into the ergoregion does not require negative energy. Independent circular-branch
integrals agree with 50-digit calculations of the three area fractions to within $1.2\times10^{-12}$ in absolute value.
\begin{figure*}[!tp]
  \centering
  \includegraphics[width=\linewidth]{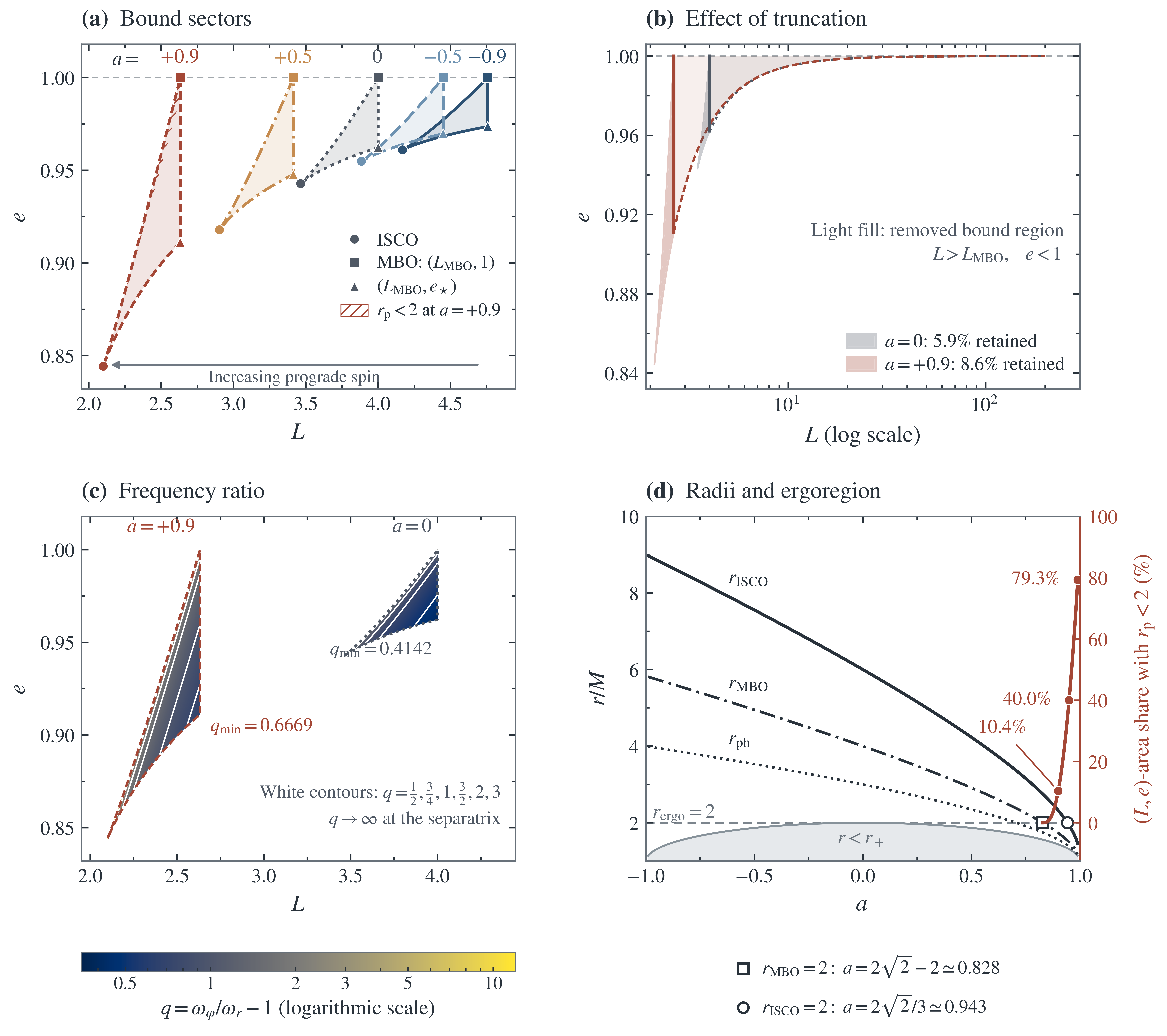}
  \caption{The bound sector \eqref{eq:existence}. (a) The sector truncated at
  $L=L_{\MBO}$ for five spins: the stable circular branch below, the unstable one (the
  separatrix) above, meeting at the ISCO (circles); squares mark the marginally bound
  orbit and triangles the closure point $(L_{\MBO},e_{\star})$. Prograde spin moves the
  sector to lower $L$ and stretches it in energy, its area rising from $0.0063$ at $a=-0.9$
  to $0.0195$ at $a=+0.9$; hatching marks periastra inside the ergosurface at $a=+0.9$.
  (b) The bound region removed by the truncation, for $a=0$ and $+0.9$. (c) The frequency
  ratio inside the sector, rational levels in white. (d) Characteristic equatorial radii
  against spin, with the ergosurface $r=2$ dashed: $r_{\MBO}$, the infimum of the periastra
  in the sector, crosses it at $a=2\sqrt2-2$ and $r_{\ISCO}$ at $a=2\sqrt2/3$; the right
  axis gives the share of the sector's uniform $\mathrm{d}L\,\mathrm{d}e$ area whose periastra lie inside $r=2$.}
  \label{fig:sector}
\end{figure*}

Both edges of the window move with spin, from $[4.1681,4.7568]$ at $a=-0.9$ to $[2.0998,2.6325]$ at $a=+0.9$, and the five spins of table~\ref{tab:radii} share no common $L$. Position in the window is therefore measured by
\begin{equation}
  \varepsilon=\frac{L-L_{\ISCO}(a)}{L_{\MBO}(a)-L_{\ISCO}(a)}\in[0,1] ,
  \label{eq:eps}
\end{equation}
a coordinate in a spin-dependent interval. A derivative at fixed $\varepsilon$ contains both the explicit spin response at fixed $L$ and the change of $L$ along the chosen family,
\begin{equation}
  \left.\frac{\mathrm{d}X}{\mathrm{d}a}\right|_{\varepsilon}
  =\underbrace{\left(\frac{\partial X}{\partial a}\right)_{L}}_{\text{spin response at fixed }L}
  +\underbrace{\left(\frac{\partial X}{\partial L}\right)_{a}
   \frac{\mathrm{d}L}{\mathrm{d}a}\Big|_{\varepsilon}}_{\text{window shift}} ,
  \label{eq:decomp}
\end{equation}
which can carry opposite signs. For comparison, we also consider families at fixed $L$ or fixed $e$, where such families exist. Over one radial period the azimuth advances by
$\Delta\varphi_{r}=2\int_{\rp}^{\ra}(\dot\varphi/\dot r)\,\mathrm{d}r$, and
\begin{equation}
  q\equiv\frac{\Delta\varphi_{r}}{2\pi}-1=\frac{\omega_{\varphi}}{\omega_{r}}-1
  =\frac{1}{\pi}\int_{\rp}^{\ra}
  \frac{2ae+(r-2)L}{r\Delta\sqrt{R}}\,\mathrm{d}r-1
  \label{eq:q}
\end{equation}
is the periastron advance per radial oscillation in units of $2\pi$. The endpoint singularities are removable: since $r^{3}R=(e^{2}-1)(r-r_{1})(r-\rp)(r-\ra)$, the sum of the roots fixes the third, and with $r=\tfrac{1}{2}(\rp+\ra)+\tfrac{1}{2}(\ra-\rp)\sin\chi$
\begin{equation}
  \begin{gathered}
    r_{1}=\frac{2}{1-e^{2}}-\rp-\ra , \\
    \Delta\varphi_{r}=2\int_{-\pi/2}^{\pi/2}
  \frac{\dot\varphi\bigl(r(\chi)\bigr)\,\mathrm{d}\chi}
  {\sqrt{(1-e^{2})\bigl(r(\chi)-r_{1}\bigr)/r(\chi)^{3}}} ,
  \end{gathered}
  \label{eq:vieta}
\end{equation}
whose integrand is smooth, the factor $\cos\chi$ of $\mathrm{d}r$ canceling that of $\sqrt R$.

Near a circular orbit $r_{\rm c}$ the radial motion linearizes: from \eqref{eq:R}, $\ddot r=\tfrac{1}{2}\partial_{r}R$, and since $R=\partial_{r}R=0$ at $r_{\rm c}$, a perturbation obeys $\delta\ddot r=\tfrac{1}{2}\partial_{r}^{2}R\,\delta r$. On the circular orbits \eqref{eq:BPT},
\begin{equation}
  \begin{gathered}
    -\frac{1}{2}\,\partial_{r}^{2}R\Big|_{\rm c}=W(r,a)\,\bigl(u^{\varphi}\bigr)^{2}, \\
    W(r,a)\equiv1-\frac{6}{r}+\frac{8a}{r^{3/2}}-\frac{3a^{2}}{r^{2}}
   \\
    =\frac{r^{2}-6r+8a\sqrt{r}-3a^{2}}{r^{2}},
  \end{gathered}
  \label{eq:W}
\end{equation}
where $u^{\varphi}=\bigl[r^{3/4}(r^{3/2}-3r^{1/2}+2a)^{1/2}\bigr]^{-1}$ is the orbital frequency $\dot\varphi$ \cite{Bardeen1972,AbramowiczKluzniak2001}. The numerator of $W$ is the ISCO polynomial, so $W>0$ on the stable branch, $W<0$ on the unstable branch, and $W=0$ at the ISCO. On the stable branch $\delta r$ oscillates at $\kappa=u^{\varphi}\sqrt W$, so $\omega_{r}/\omega_{\varphi}=\sqrt W$, and orbits of small eccentricity about $\rst$ precess at the floor
\begin{equation}
  q_{\min}=W(\rst,a)^{-1/2}-1=\frac{3}{\rst}-\frac{4a}{\rst^{3/2}}+O\bigl(\rst^{-2}\bigr) .
  \label{eq:qmin}
\end{equation}
The first term is the Schwarzschild advance and the second the Lense--Thirring precession, which opposes it for prograde orbits. Its half-integer power, inherited from the ratio $\omega/\Omega_{\rm K}\simeq2a/r^{3/2}$ of the dragging rate to the Keplerian frequency, cannot arise in a static spacetime whose metric function is analytic in $1/r$. The floor is strictly positive: with $u=\sqrt r$,
\begin{equation}
  \begin{gathered}
    W=1-\frac{6u^{2}-8au+3a^{2}}{u^{4}}, \\
    6u^{2}-8au+3a^{2}=6\Bigl(u-\frac{2a}{3}\Bigr)^{2}+\frac{a^{2}}{3}>0 ,
  \end{gathered}
  \label{eq:posdef}
\end{equation}
so $W<1$ and $q_{\min}>0$ on the stable circular branch. This excludes retrograde periastron precession in the circular limit, consistent with the small-eccentricity analysis of ref.~\cite{Bambhaniya2021}. At finite eccentricity we test the sign and monotonic trends numerically below.

The response of the floor to spin depends on what is held fixed. At a fixed conserved quantity it always falls,
\begin{equation}
  \left(\frac{\partial q_{\min}}{\partial a}\right)_{L}<0,
  \qquad
  \left(\frac{\partial q_{\min}}{\partial a}\right)_{e}<0 .
  \label{eq:qmin-sign}
\end{equation}
On the stable branch, where $\Pi>0$ and $u>1\ge|a|$,
\begin{equation}
  \begin{aligned}
  \partial_{r}W&=\frac{6(\sqrt r-a)^{2}}{r^{3}}\ge0, \\
  \partial_{a}W&=\frac{2(4\sqrt r-3a)}{r^{2}}>0,\\
  \partial_{a}L_{\rm c}&=-\frac{\Pi+2u^{3}(u-a)}{u^{3/2}s^{3/2}}<0, \\
      \partial_{a}e_{\rm c}&=\frac{a-u}{u^{3/2}s^{3/2}}<0 .
  \end{aligned}
  \label{eq:dWda}
\end{equation}
Together with $\partial_{r}L_{\rm c},\partial_{r}e_{\rm c}>0$ from \eqref{eq:signdL}, the stable orbit of given $L$ or $e$ moves outward with spin, $(\partial \rst/\partial a)_{L}=-\partial_{a}L_{\rm c}/\partial_{r}L_{\rm c}>0$ and likewise at fixed $e$, so $\mathrm{d}W/\mathrm{d}a=\partial_{a}W+\partial_{r}W\,\partial \rst/\partial a>0$. Both the explicit spin dependence of $W$ and the outward displacement of the stable orbit reduce the periastron advance along these fixed-$L$ or fixed-$e$ circular sequences. Along fixed $\varepsilon$ the floor instead rises, from $0.5617$ at $a=-0.9$ to $1.0770$ at $a=+0.9$ for $\varepsilon=0.5$, because the window term of \eqref{eq:decomp} dominates: the two terms are $-1.194$ and $+1.328$ at $a=0$, and $-5.841$ and $+8.348$ at $a=+0.9$.

On the unstable branch \eqref{eq:W} gives the proper-time Lyapunov exponent $\lambda=u^{\varphi}\sqrt{-W}$ of the circular orbit. The exponent in coordinate time is $\lambda_t=\lambda/u^t$ \cite{CardosoEtAl2009,PretoriusKhurana2007}. The ratio $u^\varphi/\lambda=\Omega_\varphi/\lambda_t$ is unchanged. At fixed $e$ the bound window runs from $L_{\rm low}(e,a)\equiv L_{\rm c}(\rus)$ to
$L_{\rm high}(e,a)\equiv L_{\rm c}(\rst)$. Just above $L_{\rm low}$, $R\simeq\lambda^{2}[(r-\rus)^{2}-\delta_{r}^{2}]$ near $\rus$ with $\delta_{r}^{2}\propto L-L_{\rm low}$, because $\rus$ is a double root of $R$ at $L_{\rm low}$. Each periastron passage then lingers near the unstable orbit for a proper time $(2/\lambda)\ln(1/\delta_{r})=\lambda^{-1}\ln(1/\delta)+\text{const}$, while the azimuth advances at the rate $u^{\varphi}$, so that
\begin{equation}
  \begin{gathered}
    q\simeq\mathcal{A}\ln\frac{1}{\delta}+\text{const}, \\
    \delta\equiv\frac{L-L_{\rm low}(e,a)}{L}, \\
    \mathcal{A}=\frac{u^{\varphi}}{2\pi\lambda}=\frac{1}{2\pi\sqrt{-W(\rus,a)}} .
  \end{gathered}
  \label{eq:logdiv}
\end{equation}
At $e=0.96$, $\mathcal{A}=0.282649$ for $a=0$ and $0.483069$ for $a=+0.9$. Independent 60-digit radial quadratures at $a=-0.5,0,0.3,0.5,0.7,0.9$ recover the coefficient to within $4.3\times10^{-10}$ relatively from secant slopes between $\delta=10^{-11}$ and $10^{-13}$.

\begin{figure*}[!tp]
  \centering
  \includegraphics[width=0.80\linewidth]{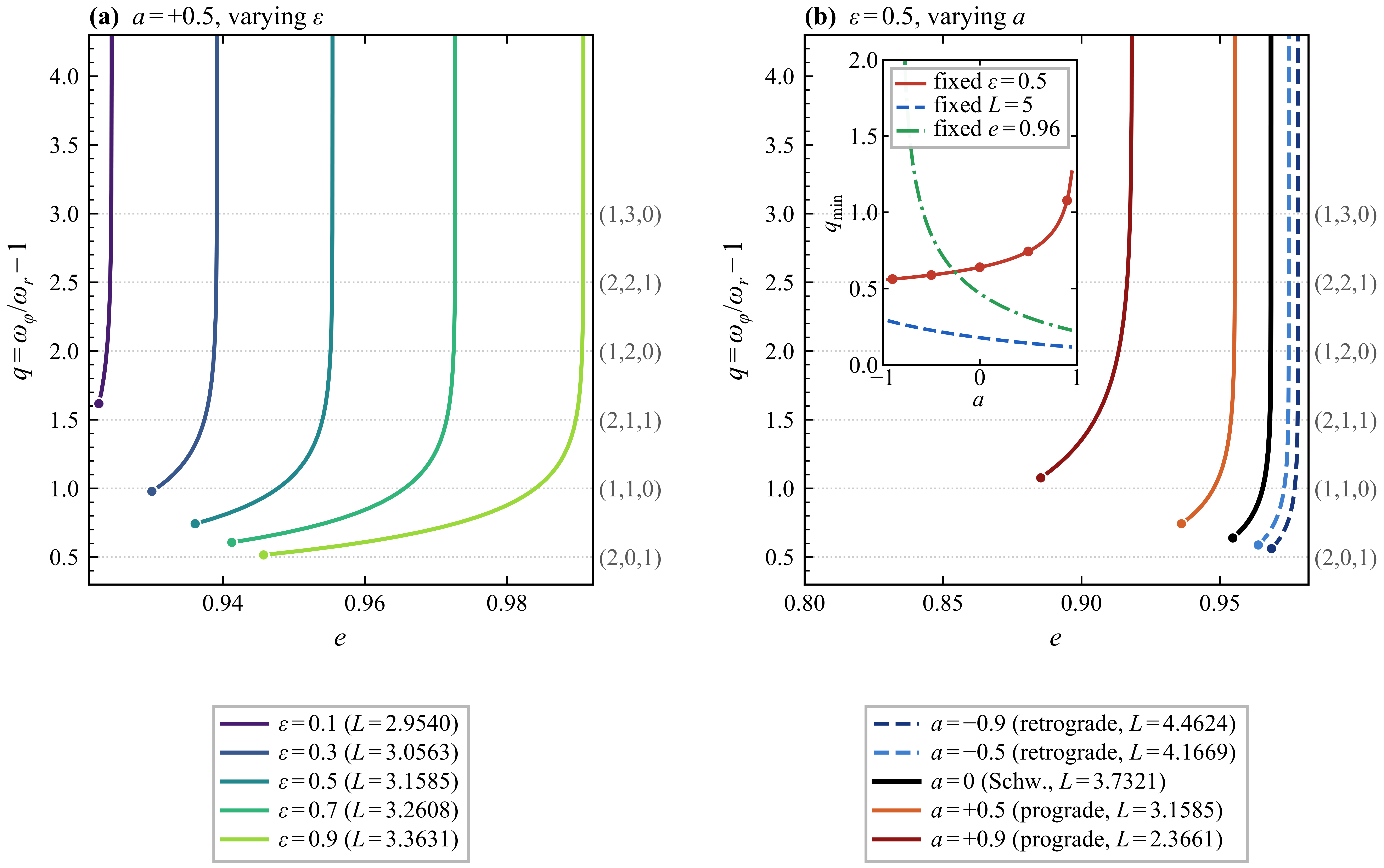}
  \caption{The frequency ratio along the energy at fixed angular momentum. Each curve
  rises from the epicyclic floor \eqref{eq:qmin} (dots) and diverges logarithmically at
  the separatrix; dotted lines mark rational $q=w+v/z$ (topologies on the right), and each
  crossing is one periodic orbit. (a) $a=+0.5$, varying $\varepsilon$. (b)
  $\varepsilon=0.5$, varying spin; eight of the ten spin pairs have disjoint $L$ windows,
  so this panel describes a fixed-$\varepsilon$ comparison. Inset: $q_{\min}$ rises with $a$ at fixed
  $\varepsilon$ but falls at fixed $L=5$ and at fixed $e=0.96$, as \eqref{eq:qmin-sign}
  requires.}
  \label{fig:qe}
\end{figure*}

\begin{figure*}[!tp]
  \centering
  \includegraphics[width=\linewidth]{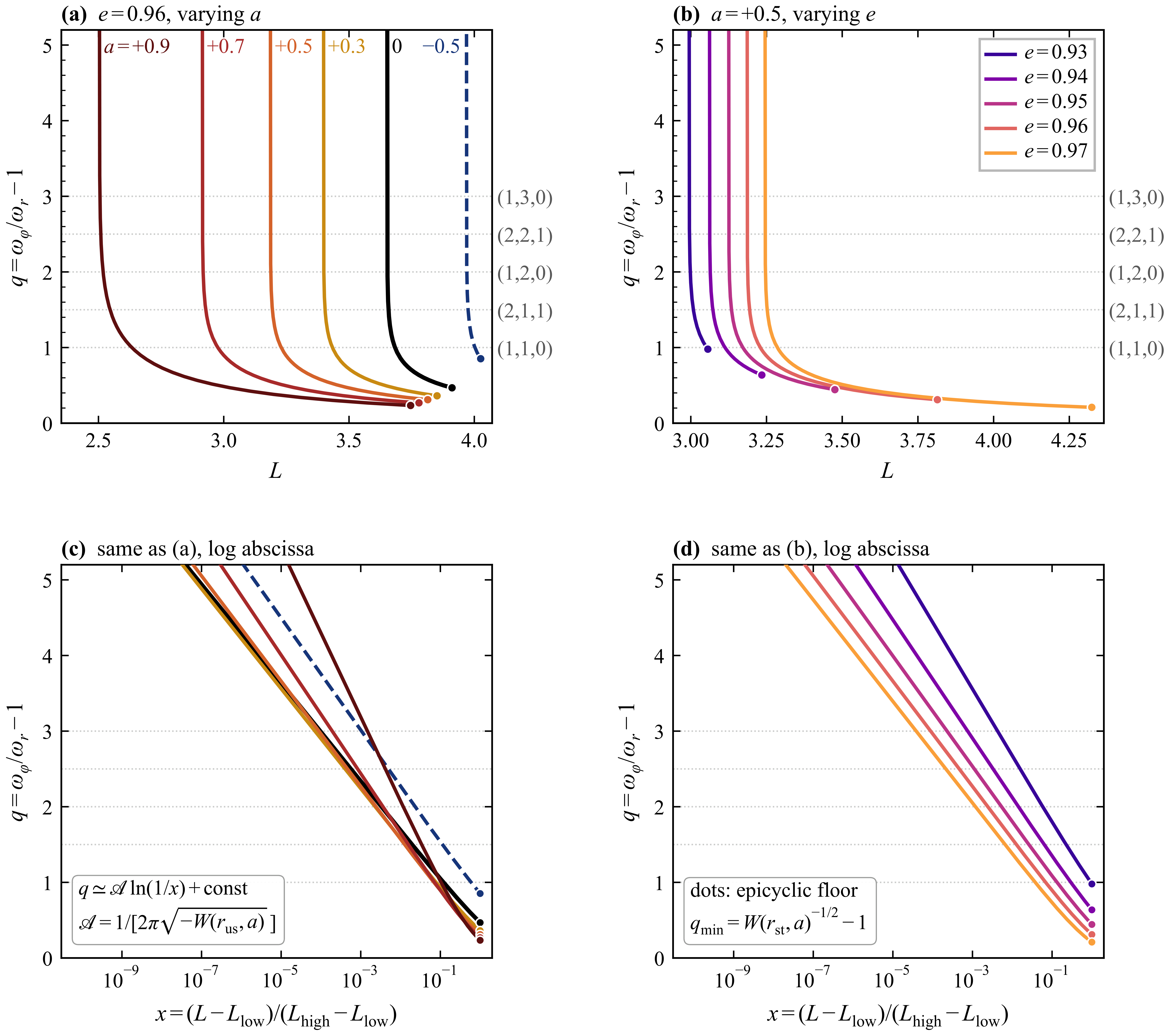}
  \caption{The frequency ratio along the angular momentum at fixed energy, the fixed-energy
  counterpart of figure~\ref{fig:qe}. Each curve falls from the logarithmic divergence at
  $L_{\rm low}=L_{\rm c}( \rus)$ to the floor at $L_{\rm high}=L_{\rm c}( \rst)$ (dots);
  no bound radial oscillation exists for $L>L_{\rm high}$. (a) $e=0.96$, varying spin: the curves
  with $a\ge0$ share $L\in[3.65256,3.74581]$, where prograde spin visibly lowers $q$. (b)
  $a=+0.5$, varying energy. (c), (d) The same curves against
  $x=(L-L_{\rm low})/\Delta L$, with $\Delta L=L_{\rm high}-L_{\rm low}$,
  on a logarithmic axis. The exact relation is
  $\delta=x\Delta L/(L_{\rm low}+x\Delta L)$, so the slope with respect to
  $\ln x$ approaches $-\mathcal{A}$ only as $x\to0$.}
  \label{fig:qL}
\end{figure*}

The curves in figures~\ref{fig:qe} and \ref{fig:qL} increase with $e$ at fixed $L$ and decrease with $L$ at fixed $e$, in agreement with the periodic-orbit classification of ref.~\cite{LevinPerezGiz2008}. An independent scan tests 2,112 interior points on 88 sequences at eight spins in $[-0.99,0.99]$, including $L>L_{\MBO}$. All sampled values have $q>0$ and the stated monotonic ordering. Doubling the quadrature nodes from 256 to 512 changes $q$ by less than $5.8\times10^{-11}$, compared with a smallest successive change of $3.2\times10^{-4}$. For $L_{\ISCO}<L<L_{\MBO}$, continuity between the circular limit and the divergent separatrix ensures that the fixed-$L$ sequence reaches every value in
\begin{equation}
  q\in\bigl(q_{\min},+\infty\bigr) ,
  \label{eq:ray}
\end{equation}
while the observed monotonicity permits a unique inversion on the checked sequences.  Since $\partial_rW\ge0$, the circular floor decreases outward and has its sector infimum at $r_\star$: $\sqrt2-1$ at $a=0$, and $0.3620$, $0.3802$, $0.4142$, $0.4802$, $0.6669$ for $a=-0.9,-0.5,0,+0.5,+0.9$. The numerical sequences approach these circular limits from above. The full bound region has no positive circular floor: $q_{\min}\simeq3/\rst\to0$ as $L\to\infty$.

A noncircular equatorial bound orbit closes if and only if $q$ is rational. Following Levin and Perez-Giz
\cite{LevinPerezGiz2008},
\begin{equation}
  \begin{gathered}
    q=w+\frac{v}{z}, \\
    z\ge1,\quad w\ge0,\quad 0\le v<z,\quad \gcd(v,z)=1 :
  \end{gathered}
  \label{eq:zwv}
\end{equation}
the orbit makes $z$ radial oscillations, whirls $w$ times near periastron on each, and visits its $z$ apastra in steps of $v$, which is defined modulo $z$. Closure takes $z$ radial periods,
\begin{equation}
  \Phi_{\rm tot}=z\,\Delta\varphi_{r}=2\pi\,(z+zw+v) ,
  \label{eq:phitot}
\end{equation}
which terminates the integration. On the monotonic $q(e)$ branches used here, rational-$q$ members are dense but have measure zero in energy. We fix $e$ by inverting the monotonic $q(e)$ and integrate $\dot r=p_{r}$, $\dot p_{r}=\tfrac{1}{2}\partial_{r}R$, and \eqref{eq:tdot-phidot} in proper time. An independent regular-anomaly integration of all 24 gallery trajectories gives closure-phase residuals below $1.1\times10^{-8}$ rad for the tabulated input parameters and confirms their $D_z$ symmetry. The largest residual is set by the precision of the original energy anchor.
\begin{figure*}[!tp]
  \centering
  \includegraphics[width=\linewidth]{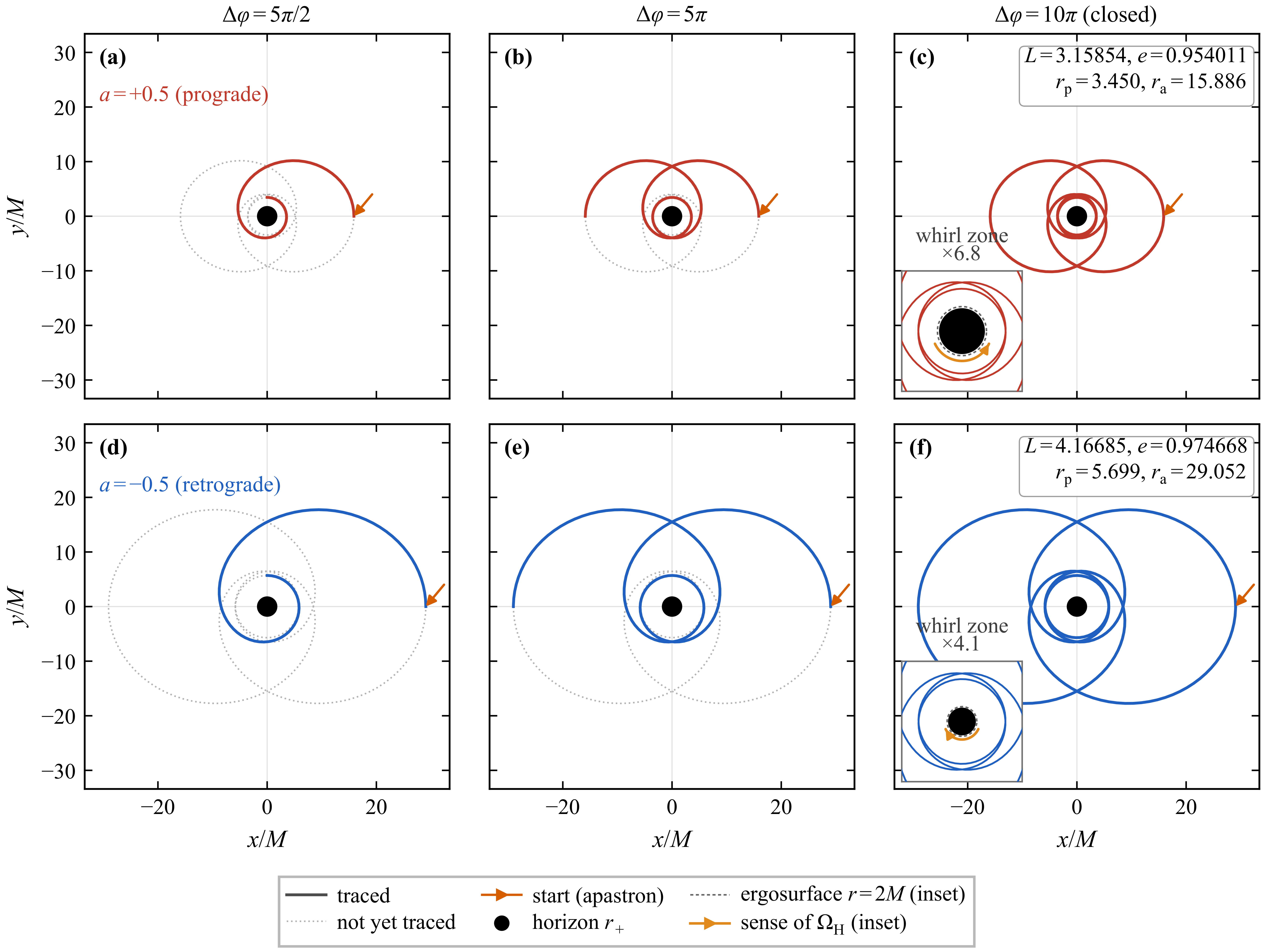}
  \caption{The $(2,1,1)$ orbit, $q=3/2$ and $\Phi_{\rm tot}=10\pi$, at
  $\varepsilon=0.5$, traced to $\Delta\varphi=5\pi/2$, $5\pi$, and $10\pi$. Top: $a=+0.5$,
  $L=3.15854$, between $\rp=3.450$ and $\ra=15.886$. Bottom: $a=-0.5$, $L=4.16685$, between
  $5.699$ and $29.052$. The angular-momentum windows are disjoint, so the comparison is
  made at matched $\varepsilon$; the fixed-$L$ derivatives are
  \eqref{eq:dragging-signs}. Insets magnify the whirl zone, with the ergosurface (dashed)
  and the sense of horizon rotation (arrow).}
  \label{fig:211}
\end{figure*}
\begin{figure*}[!tp]
  \centering
  \includegraphics[width=\linewidth,height=0.71\textheight,keepaspectratio]{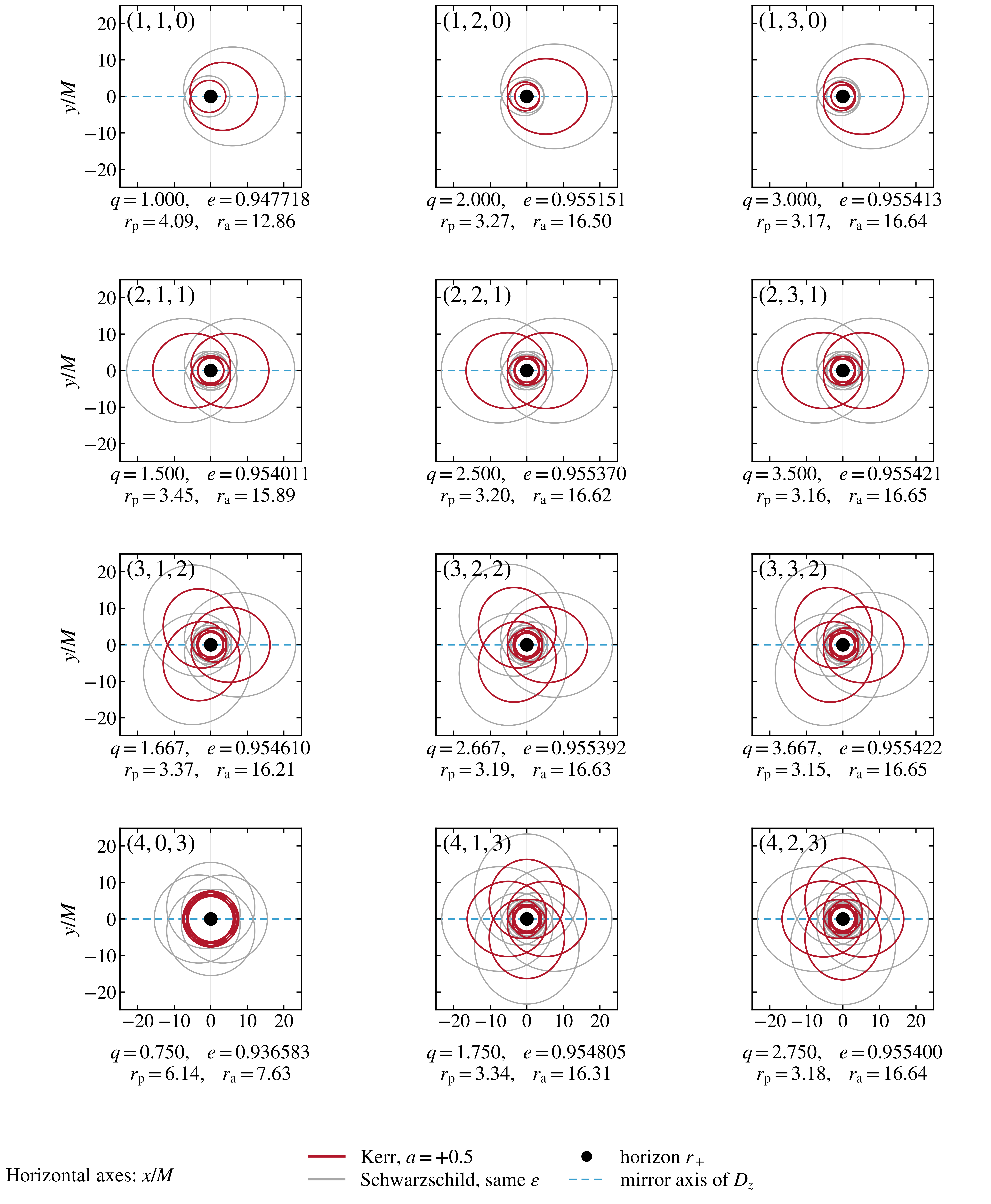}
  \caption{Twelve $(z,w,v)$ orbits at $a=+0.5$ and $\varepsilon=0.5$ (red), each over the
  Schwarzschild orbit of the same topology and $\varepsilon$ (gray), with one mirror axis
  of $D_{z}$ dashed. Rows have $z=1$ to $4$ and $v=z-1$; the fourth row starts at $w=0$ to
  include $q=3/4$. Every orbit has symmetry group $D_{z}$, at every spin. Along this
  $\varepsilon$-family the gallery survives only up to $a=0.52078$.}
  \label{fig:gallery}
\end{figure*}

\subsection{Spin dependence and comparison families}
\label{sec:spin-orbits}
\par
The orbital comparisons below specify both the topology and the parameter held fixed. The conserved specific energy $e$ is distinct from the orbital eccentricity $e_{\rm orb}=(\ra-\rp)/(\ra+\rp)$; $\varepsilon$ in \eqref{eq:eps} is a coordinate in a spin-dependent angular-momentum interval. A fixed value of $\varepsilon$ therefore does not imply a fixed value of $L$. Independent checks of the radial and circular-orbit identities were performed, together with a separate 50-digit quadrature for five representative periodic orbits. The absolute errors in $q$ are below $5.1\times10^{-13}$ and the relative differences in the closure periods are below $4.0\times10^{-10}$.

In figure~\ref{fig:211}, we follow the $(2,1,1)$ orbit, $q=3/2$ and $\Phi_{\rm tot}=10\pi$, at $a=\pm0.5$ and $\varepsilon=0.5$. The two cannot be compared at fixed $L$: their windows $[2.9029,3.4142]$ and $[3.8842,4.4495]$ are disjoint, and the orbits differ in $L$ by $31.9\%$. At the prograde orbit, $L=3.15854$, the derivatives at fixed $L$ and topology are
\begin{equation}
  \begin{gathered}
    \left(\frac{\partial \rp}{\partial a}\right)_{L}=-5.85, \\
    \left(\frac{\partial \ra}{\partial a}\right)_{L}=+98.32, \\
    \left(\frac{\partial e^{*}}{\partial a}\right)_{L}=+0.188 ,
  \end{gathered}
  \label{eq:dragging-signs}
\end{equation}
with $e^{*}(L,a)$ the energy realizing $q=3/2$. At this point the fixed-$L$ response moves the periastron inward and the apastron outward. Along $a:-0.5\to+0.5$ at fixed $\varepsilon=0.5$ and topology, the net apastron change is $-13.165$. Integrating the two terms of \eqref{eq:decomp} gives $+96.178$ from the explicit spin response at fixed $L$ and $-109.343$ from the change of $L$ along the family. The latter dominates the contraction.  Independent quadrature of the unrounded terms closes to $1.1\times10^{-8}$ in units of $M$. In section~\ref{sec:waveforms}, we relate the periastron changes to the radiated amplitude. The apsidal reflection symmetry survives rotation, although the dimensions and radial profile of the orbit can change. By \eqref{eq:R}, $\ddot r=\tfrac{1}{2}\partial_{r}R$ depends on $r$ alone and $\dot r=0$ at a turning time $\tau_{p}$, so $r(\tau)$ is even about $\tau_{p}$; by \eqref{eq:tdot-phidot}, $\dot\varphi$ depends on $r$ alone, so $\varphi-\varphi(\tau_{p})$ is odd. The reflection $(r,\varphi-\varphi_{p})\mapsto(r,\varphi_{p}-\varphi)$ thus maps the orbit to itself.

The closed orbit has the dihedral symmetry group $D_z$ at every spin (figure~\ref{fig:gallery}), while its size and shape can still change. Spin also affects the accessible topologies within a specified comparison family. Along the $\varepsilon=0.5$ family the floor rises with prograde spin and removes the low-$q$ cells: the gallery is complete only for $a<0.52078$, its lowest cell $(4,0,3)$ lying $7.1\times10^{-3}$ above the floor at $a=+0.5$, and $(1,1,0)$ disappears at $a=0.8626$.  At fixed $L$ or $e$ the floor falls with spin by \eqref{eq:qmin-sign}, and beyond the truncation every topology returns: at $a=+0.9$, where the sector excludes $(2,0,1)$ since $q=1/2<0.6669$, the orbit exists at $L=1.13\,L_{\MBO}$ and $e=0.95929$, between $\rp=3.951$ and $\ra=19.69$.

\section{Gravitational-wave signatures and parameter estimation}
\label{sec:gw}

For the conservative trajectories considered here, a closed orbit produces a periodic quadrupole waveform with a discrete harmonic spectrum. We first examine the waveform and frequency-domain changes, then estimate the local drift timescales and compare signals with the detector noise. Parameter matching and the inclined extension are used to assess which changes supply additional spin information. A relativistic equatorial check follows in section~\ref{sec:relativistic}. For the quadrupole baseline we take $M_{\rm BH}=10^{6}M_{\odot}$, $\mu/M_{\rm BH}=10^{-5}$, and $D_{L}=200$~Mpc, so that $1\,M=GM_{\rm BH}/c^{3}=4.92549$~s; $T$ is the closure period in units of $M$, $T_{\rm s}$ the same period in seconds, and $f_{1}=1/T_{\rm s}$ the orbital closure frequency.

\subsection{Waveform construction and time-domain signatures}
\label{sec:waveforms}
\par
We adopt the numerical-kludge prescription \cite{Babak2007,GairGlampedakis2006}, reading the Boyer--Lindquist coordinates of the geodesic as flat-space spherical coordinates and inserting the trajectory into the quadrupole formula. For a point mass $I^{ij}=\mu x^{i}x^{j}$, and
\begin{equation}
  h^{ij}=\frac{2\mu}{D_{L}}\,\frac{\mathrm{d}^{2}\bigl(x^{i}x^{j}\bigr)}{\mathrm{d}t^{2}}
  =\frac{2\mu}{D_{L}}\bigl(a^{i}x^{j}+a^{j}x^{i}+2v^{i}v^{j}\bigr),
  \label{eq:quad}
\end{equation}
with $v^{i}$ and $a^{i}$ the velocity and acceleration with respect to coordinate time and $2\mu/D_{L}=4.785\times10^{-21}$. On the equator $x=r\cos\varphi$, $y=r\sin\varphi$, and only $h^{xx}$, $h^{yy}$, and $h^{xy}$ survive.

We evaluate the second derivative analytically to avoid errors from differentiating an interpolated trajectory. With $p_{r}=\dot r$ carried as a state variable of the integration, and
\begin{equation}
  \begin{aligned}
    P&\equiv\dot\varphi=\frac{2ae+(r-2)L}{\mathcal{D}}, \\
    \mathcal{T}&\equiv\dot t=\frac{(r^{3}+a^{2}r+2a^{2})e-2aL}{\mathcal{D}}, \\
    \mathcal{D}&\equiv r\Delta ,
  \end{aligned}
  \label{eq:PT}
\end{equation}
two differentiations in proper time, using $\ddot r=\tfrac{1}{2}R'$ from \eqref{eq:R} and writing $C=\cos\varphi$, $S=\sin\varphi$, give
\begin{equation}
  \begin{aligned}
    \ddot x&=\tfrac{1}{2}R'C-\bigl(2P+rP'\bigr)p_{r}S-rP^{2}C, \\
    \ddot y&=\tfrac{1}{2}R'S+\bigl(2P+rP'\bigr)p_{r}C-rP^{2}S,
  \end{aligned}
  \label{eq:xdd}
\end{equation}
with $\dot x=p_{r}C-rPS$, $\dot y=p_{r}S+rPC$, and the radial derivatives
\begin{equation}
  \begin{aligned}
    P'&=\frac{L\mathcal{D}-\bigl[2ae+(r-2)L\bigr]\mathcal{D}'}{\mathcal{D}^{2}}, \\
    \mathcal{T}'&=\frac{\begin{gathered} e\,(3r^{2}+a^{2})\,\mathcal{D} \\
  -\bigl[(r^{3}+a^{2}r+2a^{2})e-2aL\bigr]\mathcal{D}'\end{gathered}}{\mathcal{D}^{2}},
  \end{aligned}
  \label{eq:PTprime}
\end{equation}
where $\mathcal{D}'=3r^{2}-4r+a^{2}$. Since $\ddot t=\mathcal{T}'p_{r}$, the coordinate-time kinematics follow as
\begin{equation}
  v^{i}=\frac{\dot x^{i}}{\mathcal{T}},
  \qquad
  a^{i}=\frac{\ddot x^{i}\,\mathcal{T}-\dot x^{i}\,\mathcal{T}'p_{r}}{\mathcal{T}^{3}} .
  \label{eq:va}
\end{equation}
The spin dependence of $P$ and $\mathcal T$ determines the coordinate-time velocities and accelerations along the orbit. In this prescription the spin dependence is inherited from the geodesic motion; the flat-space quadrupole formula itself is unchanged. The analytic derivatives agree with a fourth-order finite difference to $1.1\times10^{-7}$ and are unchanged to $3\times10^{-13}$ when the proper-time grid is refined sixfold, and the strain closes on itself to $2.5\times10^{-11}$ of its peak.

A line of sight $(\Theta,\Phi)$ defines the transverse basis $\hat e_{\Theta}=(\cos\Theta\cos\Phi,\cos\Theta\sin\Phi,-\sin\Theta)$, $\hat e_{\Phi}=(-\sin\Phi,\cos\Phi,0)$, and
\begin{equation}
  h_{+}=\tfrac{1}{2}\bigl(\hat e_{\Theta}^{i}\hat e_{\Theta}^{j}
  -\hat e_{\Phi}^{i}\hat e_{\Phi}^{j}\bigr)h_{ij},
  \qquad
  h_{\times}=\hat e_{\Theta}^{i}\hat e_{\Phi}^{j}h_{ij},
  \label{eq:hTT}
\end{equation}
evaluated at $\Theta=\Phi=\pi/4$ so that both polarizations are populated. The kludge has been compared with Teukolsky waveforms in ref.~\cite{Babak2007}, where the quadrupole--octupole and Press prescriptions generally performed better than the pure quadrupole model used here. The reported favorable comparisons at $\rp\gtrsim5M$ do not provide a universal accuracy guarantee for this prescription. Our representative fixed-$\varepsilon$ orbits reach $\rp/M=5.53,4.47,3.27$. Their absolute amplitudes and small residuals therefore require a relativistic waveform comparison before being interpreted as physical measurement accuracies. In sections~\ref{sec:waveforms}--\ref{sec:inclined}, we assess parameter dependence within this approximation; section~\ref{sec:relativistic} adds a relativistic comparison for one equatorial orbit.

By \eqref{eq:phitot} the azimuth accumulated over a closure period is an integer multiple of $2\pi$. With $t$ expressed in seconds, $h(t+T_{\rm s})=h(t)$ and
\begin{equation}
  \begin{aligned}
    h_{+,\times}(t)&=\sum_{k=-\infty}^{\infty}c^{+,\times}_{k}\,e^{2\pi\mathrm{i}kf_{1}t}, \\
    A_{k}&=2\sqrt{\bigl|c^{+}_{k}\bigr|^{2}+\bigl|c^{\times}_{k}\bigr|^{2}} :
  \end{aligned}
  \label{eq:series}
\end{equation}
the spectrum is a comb on the grid $f_{k}=kf_{1}$ with one-sided amplitudes $A_{k}$, free of windowing and leakage. For even $z$, a half-closure maps $\boldsymbol{x}$ to $-\boldsymbol{x}$, leaving the quadrupole unchanged: the waveform already repeats after $T_{\rm s}/2$ and its odd-$k$ coefficients vanish. This selection rule belongs to the quadrupole truncation, not to the complete Kerr radiation field. Over $N_{p}$ whole periods the transform is $\tilde h(f_{k})=c_{k}T_{\rm obs}$. The single-period transform $|\tilde h^{(k)}|=|c_{k}|T_{\rm s}$, by contrast, cannot be compared across spins, because $T_{\rm s}$ varies by a factor $2.155$ among the orbits below and inverts their amplitude ordering. The plotted spectra use $2^{18}$ samples per closure period. We also recomputed the nine comparison spectra below using independent anomaly--time integration and analytic Cartesian quadrupole derivatives. Doubling $32768$ samples to $65536$ leaves all reported peaks unchanged.

The spin dependence of $\varepsilon$ in \eqref{eq:eps} motivates the three comparison families used below. We follow the $(1,2,0)$ orbit ($q=2$), a representative one-leaf orbit with two whirls that exists at every spin used, at $a=-0.5$, $0$, and $+0.5$, in three families: A at fixed $\varepsilon=0.5$, mid-window; B at fixed conserved energy $e=0.97$, the fixed-energy comparison; and C at fixed orbital eccentricity $e_{\rm orb}\equiv(\ra-\rp)/(\ra+\rp)=0.68$, a shape parameter. There is no common $L$ within the three selected $[L_{\ISCO},L_{\MBO}]$ sectors.

\begin{figure*}[!tp]
  \centering
  \includegraphics[width=\linewidth]{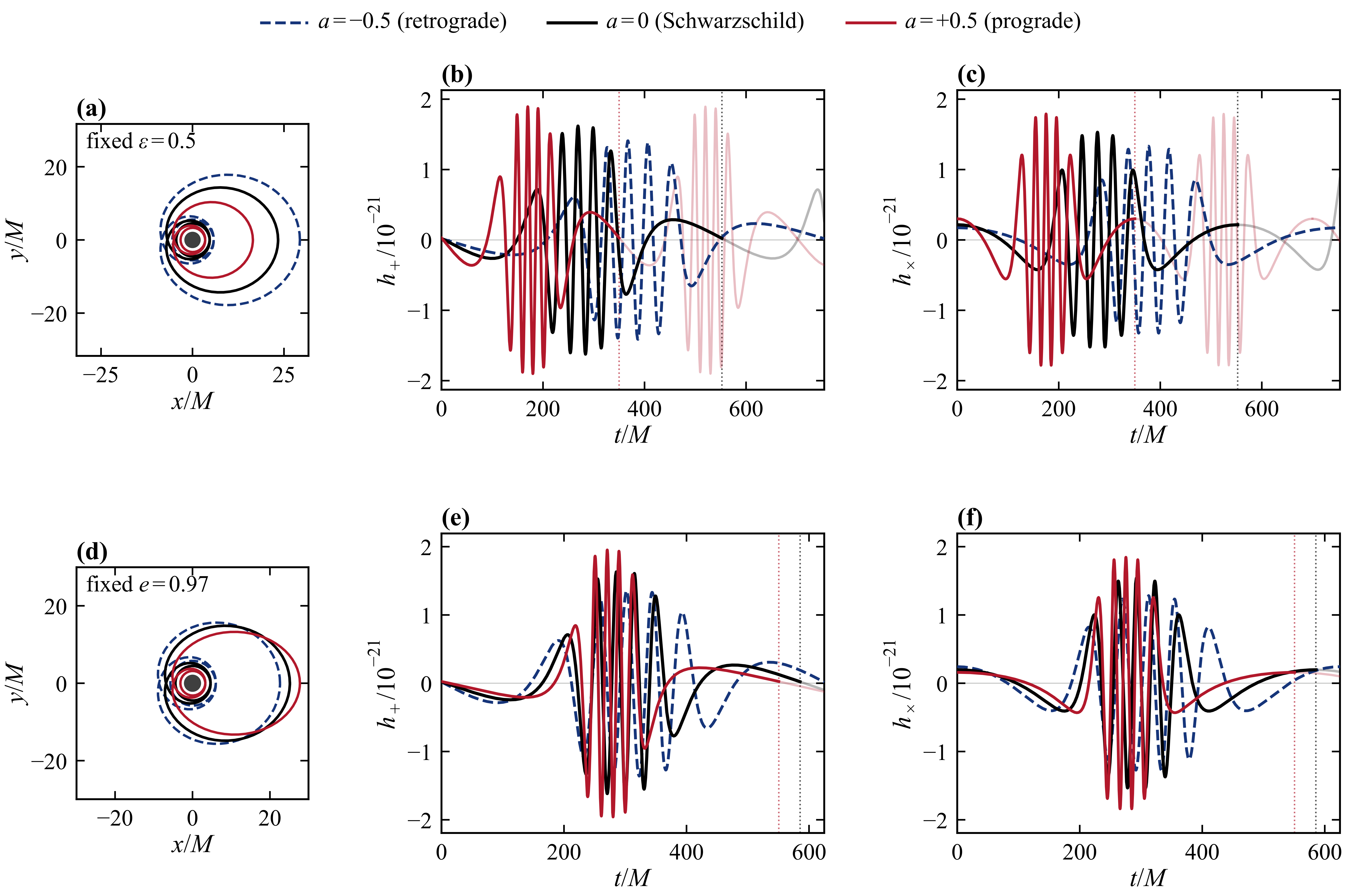}
  \caption{The $(1,2,0)$ waveform at $a=-0.5$ (dashed), $0$, and $+0.5$, from
  \eqref{eq:quad}--\eqref{eq:hTT} at $\Theta=\Phi=\pi/4$. Top row: fixed
  $\varepsilon=0.5$; bottom row: fixed $e=0.97$. Left: the
  orbits, with the horizon of $a=\pm0.5$ filled and that of $a=0$ dotted. Center and
  right: $h_{+}$ and $h_{\times}$, continued periodically beyond one period (faded), with
  dotted verticals at the closure periods. The apastron contracts with prograde spin at
  fixed $\varepsilon$ but expands at fixed $e$, while the periastron contracts in both:
  the two families have different apastron trends.}
  \label{fig:waveform}
\end{figure*}

The results in figure~\ref{fig:waveform} show families A and B. From $a=-0.5$ to $+0.5$ at fixed $\varepsilon$ the period falls by a factor $2.155$ and the apastron contracts from $29.35$ to $16.50$; at fixed $e$ the period falls by only $1.135$ and the apastron expands, from $22.60$ to $27.74$. Both agree that the periastron contracts, from $5.53$ to $3.27$ and from $5.73$ to $3.14$. Along the fixed-energy family, $e_{\rm orb}$ rises from $0.596$ to $0.797$. The opposite apastron trends illustrate the importance of the comparison condition; the fixed-$L$ local derivatives in \eqref{eq:dragging-signs} describe another specified variation and should not be identified with the full fixed-energy sequence. The largest $|h_+|$ occurs near periastron. In family A, its sampled maximum over a closure period exceeds the sampled maximum over the initial $5\%$ of that period, which begins at apastron, by factors $22.0$, $19.6$, and $15.2$ for $a=-0.5,0,+0.5$, respectively. From retrograde to prograde spin, the maximum $|h_+|$ rises by a factor $1.345$ at fixed $\varepsilon$ and $1.440$ at fixed energy. The amplitude response therefore also depends on the chosen orbital family.

\subsection{Frequency-domain signatures}
\label{sec:spectrum}
\begin{figure*}[!tp]
  \centering
  \includegraphics[width=\linewidth]{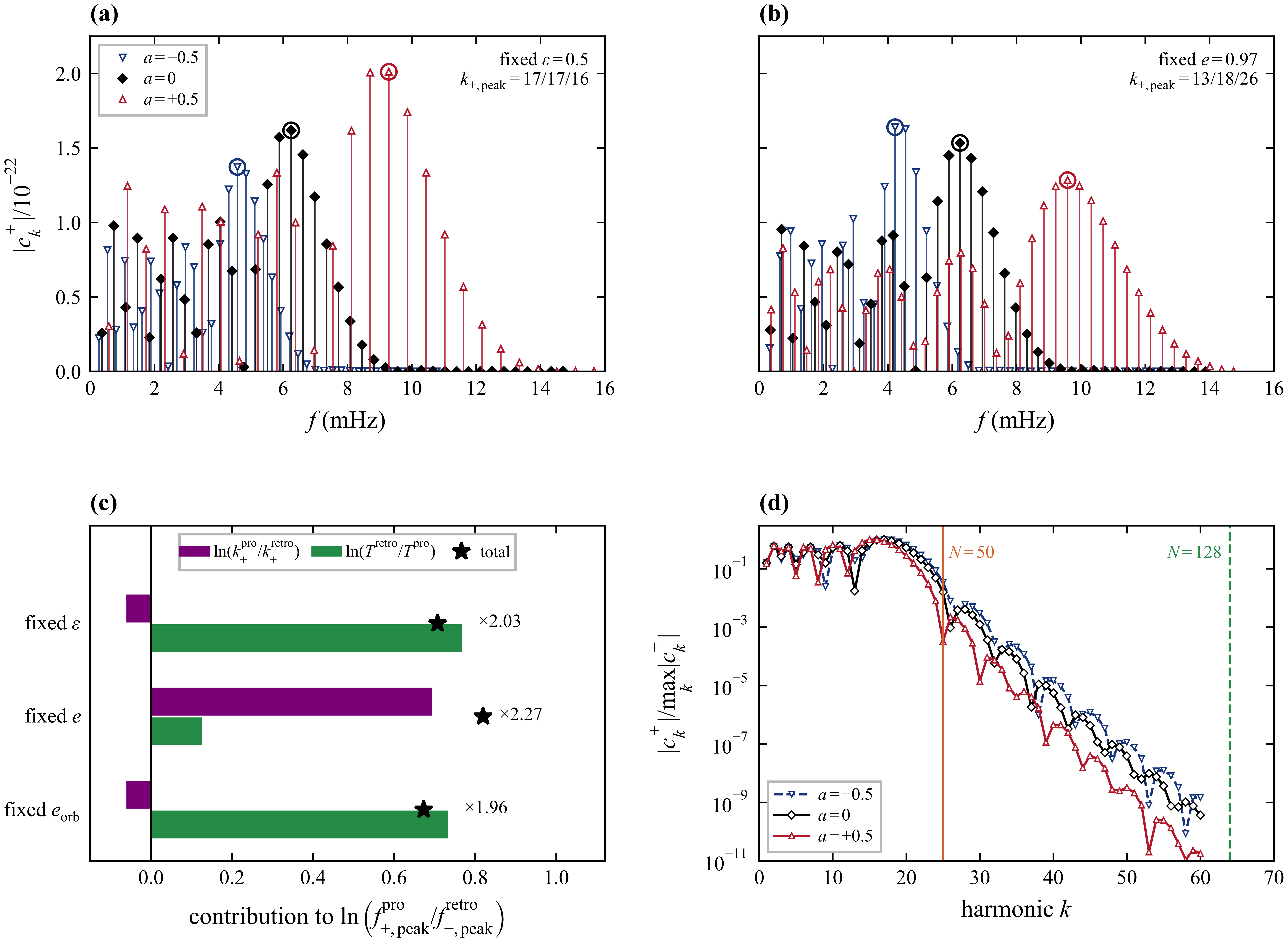}
  \caption{Single-polarization harmonic combs of the $(1,2,0)$ waveform at
  fixed $\varepsilon=0.5$ (a) and fixed $e=0.97$ (b), with the same amplitude scale.
  Each vertical line is a discrete coefficient $|c_k^+|$ at $f_k=k/T_{\rm s}$;
  circles mark the strain-amplitude maxima. Both panels display
  $1\le k\le40$ within $0\le f\le16$ mHz. (c) Separate signed contributions
  of the peak harmonic index and closure period to
  $\ln(f^{\rm pro}_{+,\rm peak}/f^{\rm retro}_{+,\rm peak})$ in the three
  comparison families. The legend abbreviates $k_{+,\rm peak}$ as $k_+$;
  stars mark the total. (d) Relative reference amplitudes for family A,
  with the Nyquist indices $k=N/2$ of $N=50$ and $128$ marked for comparison.
  The reference spectra use $2^{18}$ samples; the curves are not the output
  of the two indicated coarse samplings. Their tails do not by themselves
  provide an error bound for the spectral coefficients.}
  \label{fig:comb}
\end{figure*}

For circular motion the quadrupole radiation is at twice the azimuthal frequency. Here $\Omega_{\varphi}/\Omega_r=3$, so $2f_{\varphi}=6f_1$, but this line accounts for only $1.3$--$4.6\%$ of $\sum_{k>0}|c_k^+|^2$ in family A. This is a single-polarization strain variance fraction. We define $k_{+,\rm peak}$ by the maximum of $|c_k^+|$ at the stated viewing angles; its frequency factorizes as
\begin{equation}
  f_{+,\rm peak}=k_{+,\rm peak}\,f_{1}.
  \label{eq:twohandles}
\end{equation}
In figure~\ref{fig:comb}(a--c), we separate the change of this strain peak into the closure period and harmonic-index contributions. In family A, $e_{\rm orb}=0.669$--$0.683$ and $k_{+,\rm peak}=17,17,16$: the period supplies $108.6\%$ of the logarithmic frequency shift and the index offsets $8.6\%$. The prograde $k=16$ and $17$ amplitudes differ by only $0.23\%$, so the integer peak is a sensitive summary of this projected spectrum. In family B, the period changes by a factor $1.135$ while $e_{\rm orb}=0.596$--$0.797$ and $k_{+,\rm peak}=13,18,26$; the index supplies $84.6\%$ of the logarithmic shift. The resulting peak-frequency increases are $103\%$ in A and $127\%$ in B. Family C holds $e_{\rm orb}=0.68$ fixed but still has $k_{+,\rm peak}=17,17,16$, with the prograde winning amplitude $7.3\%$ above the next highest line. Equal eccentricity therefore does not fix the harmonic content or the entire orbit.

The peaks above refer to the projected strain amplitude. They are distinct from maxima of the radiated energy or of the characteristic strain used below. The results in figure~\ref{fig:comb}(d) show the rapidly decreasing, oscillatory amplitude tail of family A and the Nyquist indices for two sampling choices. The plotted coefficients use $2^{18}$ samples per closure period. As a separate check, $N=128$ reproduces the reference moduli for $1\le k\le40$ to a maximum relative difference of $1.1\times10^{-5}$ across the nine comparison orbits; this bound does not extend to the weak lines near its Nyquist bin. Independent trajectory and quadrupole evaluations agree on the displayed lines in panels (a,b) to $5\times10^{-10}$ of each spectrum's peak amplitude.

\subsection{Observation time and detectability}
\label{sec:data}
\par
For a detector with one-sided noise power spectral density $S_{n}(f)$, the matched-filter inner product can be approximated by a diagonal line sum for signals on a common frequency grid, observed over whole periods, when the noise varies slowly across each resolved line \cite{CutlerFlanagan1994}. With $\tilde h(f_{k})=c_{k}T_{\rm obs}$ and bins of width $1/T_{\rm obs}$,
\begin{equation}
  \begin{aligned}
    \langle h_{1}|h_{2}\rangle
  &=4\,\mathrm{Re}\int_{0}^{\infty}\frac{\tilde h_{1}\tilde h_{2}^{*}}{S_{n}}\,\mathrm{d}f
   \\
    &\simeq4T_{\rm obs}\sum_{k\ge1}
  \frac{\mathrm{Re}\bigl[c^{+}_{1k}c^{+*}_{2k}+c^{\times}_{1k}c^{\times*}_{2k}\bigr]}
  {S_{n}(f_{k})} ,
  \end{aligned}
  \label{eq:inner-line}
\end{equation}
and $\rho^{2}=\langle h|h\rangle=\sum_{k}A_{k}^{2}T_{\rm obs}/S_{n}(f_{k})$. A line therefore has characteristic strain $h_{c}=A_{k}\sqrt{f_{k}T_{\rm obs}}$, against the noise strain $h_{n}=\sqrt{fS_{n}}$, such that $(h_{c}/h_{n})^{2}$ is its contribution to $\rho^{2}$ \cite{Moore2015}. The burst form $2f|\tilde h|=A_{k}f_{k}T_{\rm obs}$ exceeds it by the square root of the number of cycles, $\sqrt{f_{k}T_{\rm obs}}$, so its ratio to $h_{n}$ at a single frequency is not a signal-to-noise ratio. We take the analytic LISA design-noise fit of Robson, Cornish, and Liu \cite{RCL2019}, the same form with the arm lengths and noise budgets of Taiji \cite{Taiji2017} and TianQin \cite{TianQin2016}, and the galactic confusion foreground of a four-year mission for all three. The two polarization products are summed using these scalar noise curves as a sensitivity proxy for comparing the waveforms. A time-dependent detector response is not included in this sensitivity proxy; it is included separately in section~\ref{sec:relativistic}. The minima of $h_{n}$ are $8.55\times10^{-22}$ at $4.26$~mHz (LISA), $4.58\times10^{-22}$ at $5.46$~mHz (Taiji), and $1.18\times10^{-21}$ at $9.40$~mHz (TianQin).

A periodic orbit is a snapshot of an inspiral, so the time for which it can be observed is limited by radiation reaction. We estimate this limit locally. In the flux and drift estimates below, overdots denote coordinate-time derivatives. In units $G=c=M=1$ the quadrupole fluxes of the orbit itself, averaged over a closure period, change its constants at the rates
\begin{equation}
  \begin{aligned}
    \dot e&=-\frac{\mu}{5}\bigl\langle\dddot Q_{ij}\dddot Q_{ij}\bigr\rangle, \\
    \dot L&=-\frac{2\mu}{5}\,\epsilon_{zjk}\bigl\langle\ddot Q_{ja}\dddot Q_{ka}\bigr\rangle, \\
    Q_{ij}&=\bigl(x_{i}x_{j}\bigr)^{\rm TF},
  \end{aligned}
  \label{eq:flux}
\end{equation}
which reproduce the Peters--Mathews fluxes of Keplerian ellipses \cite{PetersMathews1963,Peters1964}. An independent calculation using analytic Cartesian derivatives and radial quadrature agrees with the five Kerr flux pairs in table~\ref{tab:snr} to $4.4\times10^{-9}$ relative accuracy. A 60-digit period-derivative check changes their $T_{\rm coh}$ values by less than $8.2\times10^{-6}$ relative to the original finite differences, leaving the displayed numbers unchanged. They drive the radial frequency $f_{r}=1/T_{r}$, with $T_{r}=T_{\rm s}/z$ the radial period, at $\dot f_{r}=-\dot T_{r}/T_{r}^{2}$, where $\dot T_{r}=\partial_{e}T_{r}\,\dot e+\partial_{L}T_{r}\,\dot L$, and the frequency ratio at $\dot q=\partial_{e}q\,\dot e+\partial_{L}q\,\dot L$. Each line of the waveform belongs to a harmonic $nf_{r}+mf_{\varphi}$ of the two orbital frequencies, $f_{\varphi}=(1+q)f_{r}$. In these examples, the $m=+2$ component, which rotates with the orbit, accounts for all but $6\times10^{-4}$ of the summed squared strain amplitudes of the $m$ components. A line at frequency $f=[n+2(1+q)]f_{r}$ therefore drifts at $(f/f_{r})\dot f_{r}+2\dot q f_{r}$ and leaves its frequency bin after
\begin{equation}
  T_{\rm coh}(f)=\Bigl|\frac{f}{f_{r}}\,\dot f_{r}+2\dot q\,f_{r}\Bigr|^{-1/2} ,
  \label{eq:tcoh}
\end{equation}
while the gap $g=e_{\rm sep}(L)-e$ between the energy and the barrier top at the same $L$ changes at $\dot g=e_{\rm sep}'(L)\,\dot L-\dot e$. For $\dot g<0$ we define the local gap timescale $\tau=g/|\dot g|$. This extrapolates the instantaneous fluxes and is not an integration of the trajectory to the separatrix. We select the line of maximum $A_k$ as the reference for $T_{\rm coh}$. For the $(1,2,0)$ orbits $\tau=2.7$--$3.2$~d and this line has the drift timescale $T_{\rm coh}=0.4$--$0.9$~d under the one-resolution-bin convention of \eqref{eq:tcoh}. For these $(1,2,0)$ orbits the two drifts have opposite signs, $f_{r}$ falling and $q$ rising as the orbit approaches the separatrix, and the second exceeds the first by a factor $1.5$ to $4.8$, so neither alone sets $T_{\rm coh}$. The $(3,2,2)$ orbit, closer to the separatrix, has a local gap timescale of $0.4$~d; the corresponding estimate for the $(2,1,1)$ orbit is $15$~d. At fixed $M_{\rm BH}$, $\tau\propto\mu^{-1}$ and $T_{\rm coh}\propto\mu^{-1/2}$.

\begin{figure*}[!tp]
  \centering
  \includegraphics[width=0.97\linewidth]{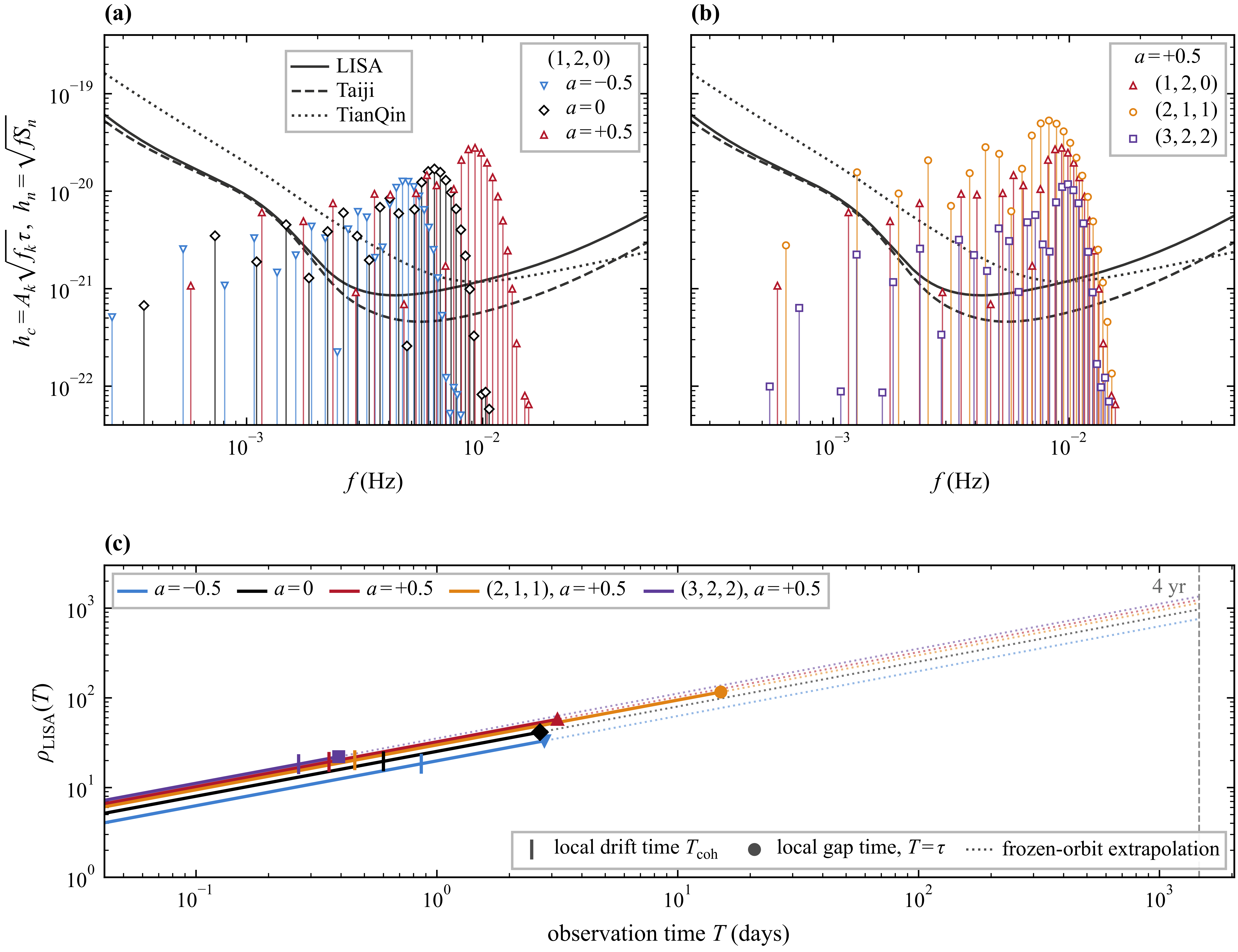}
  \caption{Characteristic strain of the line spectra, $h_{c}=A_{k}\sqrt{f_{k}\tau}$,
  normalized using the local gap timescale $\tau$ of each orbit (table~\ref{tab:snr}), against the
  noise strain $h_{n}$ of LISA (solid), Taiji (dashed), and TianQin (dotted);
  $(h_c/h_n)^2$ is each line's contribution to $\rho_{\tau}^2$.
  (a) The $(1,2,0)$ orbit at three spins: prograde orbits are louder and higher in
  frequency. (b) Three topologies at $a=+0.5$. (c) Growth of the LISA signal-to-noise
  ratio with observing time, $\rho\propto T^{1/2}$, marked at the local gap-time estimate (filled
  symbols); ticks mark the coherence time \eqref{eq:tcoh} of the maximum-$A_k$ line, and the
  dotted continuations show the frozen-orbit extrapolation to four years. }
  \label{fig:strain}
\end{figure*}

For comparison with a four-year frozen-orbit normalization $\rho_4$, we define the formal local-amplitude extrapolation
\begin{equation}
  \rho_{\tau}=\Bigl[\sum_{k}\frac{A_{k}^{2}\,\tau}{S_{n}(f_{k})}\Bigr]^{1/2}
  =\rho_{4}\sqrt{\frac{\tau}{4\,{\rm yr}}} ,
  \label{eq:rhotau}
\end{equation}
smaller by a factor $10$--$60$, with $\rho_{\tau}\propto\mu^{1/2}/D_{L}$. The results in table~\ref{tab:snr} and figure~\ref{fig:strain} give $\rho_{\tau}=16$--$235$. Within the adopted sensitivity model, Taiji gives the largest formal SNR for the sampled orbits, by about a factor of two over LISA; TianQin, whose sensitivity peaks near $9.4$~mHz, approaches LISA only for the prograde orbits, whose combs sit highest. Prograde spin makes the $(1,2,0)$ orbit louder and higher in frequency, $\rho_{\tau}$ rising from $a=-0.5$ to $+0.5$ by $1.7$ in LISA and $1.9$ in Taiji. The factor $(\tau/T_{\rm coh})^{1/2}=1.8$--$3.0$ for the $(1,2,0)$ examples is a formal duration scaling at fixed amplitude.  The finite-window comparison below uses the same $T_{\rm coh}$ for both its residual norm and its signal-to-noise ratio.
\begin{table*}[!tp]
\centering
\caption{Local drift timescales and formal signal-to-noise estimates of the periodic orbits at fixed
  $\varepsilon=0.5$, for $M_{\rm BH}=10^{6}M_{\odot}$, $\mu/M_{\rm BH}=10^{-5}$, and
  $D_{L}=200$~Mpc. $\tau=g/|\dot g|$ is the local gap timescale and $T_{\rm coh}$ the drift
  time \eqref{eq:tcoh} of the maximum-$A_k$ line, both from the fluxes \eqref{eq:flux}; the
  middle columns give $\rho_{\tau}$ of \eqref{eq:rhotau}, $\rho_{4}$ is the four-year
  value a frozen orbit would give, and $f_{A,\rm peak}$ is the frequency of the line with
  maximum $A_k$. It also maximizes $h_c$ for these five cases. All signal-to-noise ratios scale as $1/D_{L}$.}
  \label{tab:snr}
\begin{tabular}{lrccccccc}
  \hline\hline
  topology & $a$ & $\tau$ (d) & $T_{\rm coh}$ (d) & LISA & Taiji & TianQin
  & $\rho_{4}$ (LISA) & $f_{A,\rm peak}$ (mHz)\\
  \hline
  $(1,2,0)$ & $+0.5$ & $\phantom{0}3.17$ & $0.36$ & $\phantom{0}57.6$ & $117.5$ & $51.1$ & $1237$ & $9.284$\\
  $(2,1,1)$ & $+0.5$ & $15.09$ & $0.46$ & $116.1$ & $234.6$ & $96.4$ & $1142$ & $8.198$\\
  $(3,2,2)$ & $+0.5$ & $\phantom{0}0.39$ & $0.27$ & $\phantom{0}22.1$ & $\phantom{0}45.3$ & $20.5$ & $1351$ & $9.865$\\
  $(1,2,0)$ & $\phantom{+}0.0$ & $\phantom{0}2.68$ & $0.60$ & $\phantom{0}41.5$ & $\phantom{0}81.4$ & $27.2$ & $\phantom{0}968$ & $6.247$\\
  $(1,2,0)$ & $-0.5$ & $\phantom{0}2.79$ & $0.86$ & $\phantom{0}33.2$ & $\phantom{0}60.4$ & $15.9$ & $\phantom{0}759$ & $4.577$\\
  \hline\hline
  \end{tabular}
\end{table*}

\subsection{Parameter degeneracies and estimation precision}
\label{sec:precision}

The spin-dependent part of the radial function is
\begin{equation}
  \begin{aligned}
    R&=R_{\rm S}-\frac{4aeL}{r^3}
 +a^2\left[\frac{e^2-1}{r^2}+\frac{2e^2}{r^3}\right], \\
    R_{\rm S}&=e^2-\left(1-\frac2r\right)\left(1+\frac{L^2}{r^2}\right).
  \end{aligned}
  \label{eq:dRkerr}
\end{equation}
These terms change the turning points and orbital frequencies, but changing the position of an orbit within a fixed-topology family also changes these quantities. A visible waveform difference at fixed parameters therefore does not establish a spin measurement. We first compare the $(1,2,0)$ Kerr signals at $\varepsilon=0.5$ with Schwarzschild templates of the same topology. Adjusting the template mass places the closure frequencies on a common grid.  At finite observation time, unequal frequencies have overlapping window-broadened lines; their overlap is not generally zero. The common-frequency calculation isolates the harmonic pattern, and a finite-window check is given below. The reference grid is $f_1^{\rm obs}=0.36749$~mHz with the adopted LISA noise. All spins are rescaled to this grid to compare harmonic shapes.

The match is
\begin{equation}
 \mathcal{M}=\max_{t_0,\psi_0}
 \frac{\langle h_1|h_2\rangle}
 {\sqrt{\langle h_1|h_1\rangle\langle h_2|h_2\rangle}}.
 \label{eq:match}
\end{equation}
Here $t_0$ shifts the orbital phase in time, while $\psi_0$ rotates the orbit in its plane. For table~\ref{tab:match}, we use an overall-phase approximation, motivated by the dominant $m=+2$ contribution. For its six optimized-$\varepsilon$ examples, direct fits of the physical orientation change the mismatch by less than $1.5\times10^{-9}$ absolutely, or $1.5\times10^{-5}$ relatively.

For an amplitude-adjusted template the minimum squared residual is exactly
\begin{equation}
 A_* = \frac{\langle h|h_{\rm S}\rangle}{\langle h_{\rm S}|h_{\rm S}\rangle},
 \qquad d^2\equiv\|h-A_*h_{\rm S}\|^2=\rho^2(1-\mathcal{M}^2).
 \label{eq:residual}
\end{equation}
The unit-residual condition of the waveform-accuracy analysis in ref.~\cite{LOB2008} then gives the benchmark
\begin{equation}
 d^2<1\quad\Longleftrightarrow\quad
 \rho<\rho_1\equiv(1-\mathcal{M}^2)^{-1/2}
 \simeq[2(1-\mathcal{M})]^{-1/2}.
 \label{eq:lob}
\end{equation}
Failure to satisfy it is not, by itself, a detection significance or a model-selection result. In particular, a small best-fit residual and a small parameter bias are different requirements \cite{CutlerVallisneri2007}.
\begin{table}[tbp]
\centering
\caption{Common-frequency line comparison using the adopted LISA noise at
$f_1^{\rm obs}=0.36749$~mHz. The mass is adjusted to align the closure frequencies. The final
column is the unit-residual benchmark of \eqref{eq:lob}.}
\label{tab:match}
\begin{tabular}{rcccc}\hline\hline
 & $\varepsilon=0.5$ & $\varepsilon$ free & & \\
$a$ & $1-\mathcal M$ & $1-\mathcal M$ & $\varepsilon_* -0.5$ & $\rho_1$\\\hline
$-0.5$ & $0.0163$ & $3.61\times10^{-5}$ & $+0.01257$ & $117.7$ \\
$-0.3$ & $0.00744$ & $1.5\times10^{-5}$ & $+0.00851$ & $182.7$ \\
$-0.1$ & $0.00108$ & $1.95\times10^{-6}$ & $+0.00326$ & $505.9$ \\
$+0.1$ & $0.00146$ & $2.35\times10^{-6}$ & $-0.00383$ & $461.2$ \\
$+0.3$ & $0.0188$ & $2.63\times10^{-5}$ & $-0.01393$ & $137.8$ \\
$+0.5$ & $0.0814$ & $9.55\times10^{-5}$ & $-0.02973$ & $72.4$ \\
\hline\hline\end{tabular}
\end{table}

\begin{figure*}[!tp]\centering
\includegraphics[width=0.94\linewidth]{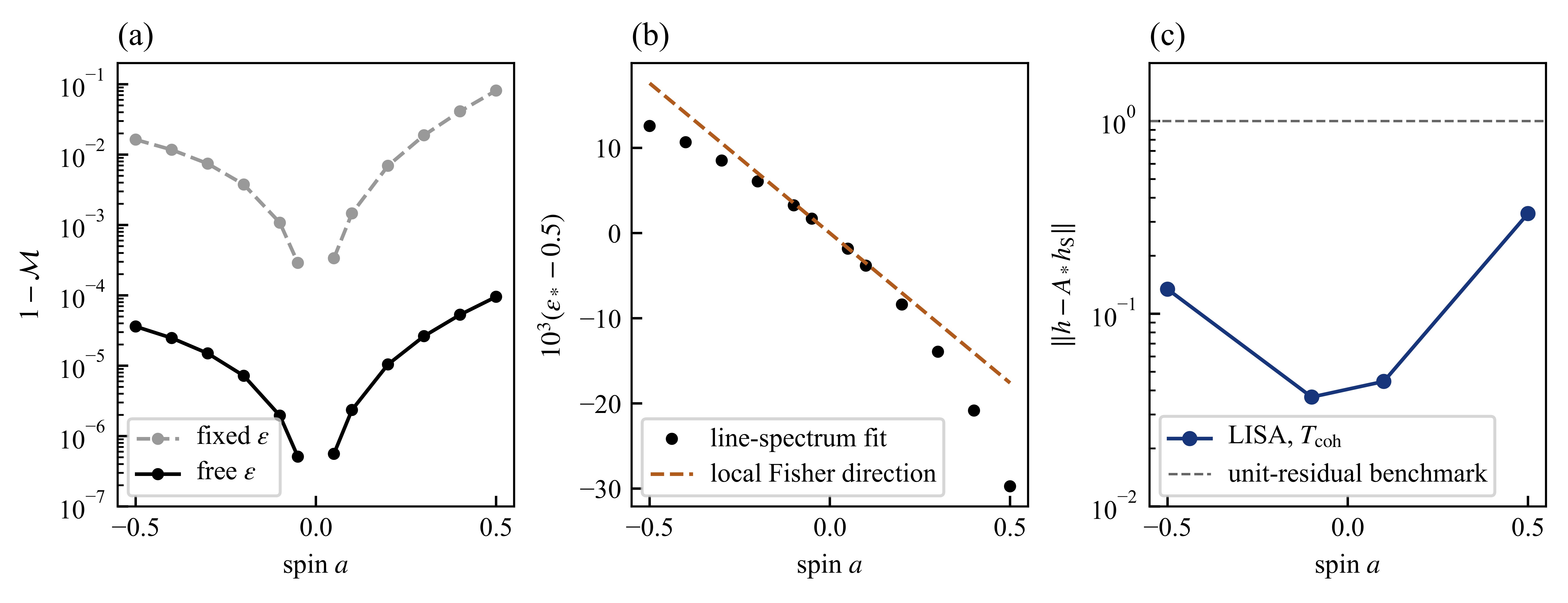}
\caption{Equatorial degeneracy. (a) Common-frequency line mismatches with fixed and
free $\varepsilon$. (b) The fitted orbital shift and the five-parameter local Fisher direction at $a=0$.
(c) Finite-window residual norms for the four LISA examples in
table~\ref{tab:finite-match}. The dashed line is a unit-residual benchmark.}\label{fig:da}
\end{figure*}

Allowing $\varepsilon$ to vary reduces the line-spectrum mismatch by factors of about $450$--$850$ in the sampled range $0.1\le |a|\le0.5$, with $|\varepsilon_*-0.5|<0.03$ (table~\ref{tab:match}). The local Fisher matrix $\Gamma_{ij}=\langle\partial_i h|\partial_j h\rangle$, evaluated for $(\ln A,t_0,\psi_0,a,\varepsilon)$ on this common grid, gives $\mathrm{corr}(a,\varepsilon)=0.99914$ at $a=0$. Allowing $\varepsilon$ to vary raises $\sigma_a\rho$ from $2.0$ to $48.4$, a factor of about $24$. With fourth-order derivatives, halving the steps and doubling waveform sampling change the latter value by less than $10^{-6}$ relatively. Keeping $\psi_0$ fixed changes it by only $1.3\times10^{-5}$ relatively at this point. The local Schwarzschild-template shift is $\varepsilon_*\simeq0.5-0.03519a$, consistent with direct small-spin fits and the Fisher degeneracy direction in figure~\ref{fig:da}(b). These are local information measures within the specified model and parameter set \cite{CutlerFlanagan1994,Vallisneri2008}.

We next evaluate the frequency-domain inner product of finite, real time series, with both polarizations and the same noise model. The observation length is $T_{\rm coh}$ of the maximum-$A_k$ line for each signal, rounded down to the 4~s sampling grid. The template's orbital parameter, frequency scale, time phase, and in-plane orientation are varied, and its amplitude is eliminated with \eqref{eq:residual}. In table~\ref{tab:finite-match}, we report locally optimized candidate templates. At the fitted parameters, independent refinements of the time step, orbital-phase grid, and Fourier quadrature change the residual norms by less than $3.3\times10^{-6}$ relatively. Refitting with a 10\% Tukey taper changes them by at most $4.3\%$, measuring sensitivity to the window boundaries.
\begin{table*}[!tp]
\centering
\caption{Finite-window LISA comparison at each signal's own physical frequencies,
for $M=10^6M_\odot$, $\mu/M=10^{-5}$, and $D_L=200$~Mpc. The column $M_{\rm S}/M$ gives the fitted
Schwarzschild template mass divided by the Kerr signal mass; it is distinct from
the source mass ratio $\mu/M$. All residuals use the same
window as the stated SNR. }\label{tab:finite-match}
\small
\begin{tabular}{rrrrrrr}\hline\hline
$a$ & $T$ (d) & $\rho$ & $1-\mathcal M$ & $\varepsilon_*$ & $M_{\rm S}/M$ & $d$\\\hline
$-0.5$ & $0.861$ & $18.42$ & $2.65\times10^{-5}$ & $0.51253$ & $1.3299$ & $0.134$ \\
$-0.1$ & $0.650$ & $19.35$ & $1.82\times10^{-6}$ & $0.50326$ & $1.0655$ & $0.037$ \\
$+0.1$ & $0.550$ & $19.80$ & $2.53\times10^{-6}$ & $0.49617$ & $0.9346$ & $0.045$ \\
$+0.5$ & $0.357$ & $19.40$ & $0.000146$ & $0.47026$ & $0.6710$ & $0.331$ \\
\hline\hline\end{tabular}
\end{table*}

The finite-window fits support a spin--orbit degeneracy for the sampled conservative waveforms. Other topologies, viewing directions, parameter freedoms, and inspiral evolution can change the result. Interpreting these small residuals as physical constraints requires an assessment of waveform-model errors. A limited relativistic test of the radiation prescription and orbital evolution is given in section~\ref{sec:relativistic}.

\subsection{Additional information from inclined motion}
\label{sec:inclined}

Inclining an equatorial periodic family introduces polar motion and another fundamental frequency. The resulting three-dimensional trajectory is generally quasiperiodic: commensurability of the radial and azimuthal frequencies alone does not ensure closure of the polar motion. Commensurate radial and polar frequencies provide a classification of generic Kerr orbits, without requiring closure of the full three-dimensional trajectory \cite{GrossmanLevinPerezGiz2012}. We use this extension to study additional spectral information.

Off the equator the difference between the two symmetries becomes structural. In Mino time, $\mathrm{d}\lambda=\mathrm{d}\tau/\Sigma$ with $\Sigma=r^{2}+a^{2}\cos^{2}\theta$, the radial and polar motions decouple completely \cite{Carter1968,Mino2003}. With $z=\cos\theta$ and the Carter constant $Q$,
\begin{equation}
  \begin{aligned}
  \Bigl(\frac{\mathrm{d}z}{\mathrm{d}\lambda}\Bigr)^{2}
  &=Q(1-z^{2})-z^{2}\bigl[a^{2}(1-e^{2})(1-z^{2})+L^{2}\bigr],\\
  \frac{\mathrm{d}\varphi}{\mathrm{d}\lambda}
  &=\frac{L}{1-z^{2}}-ae+\frac{a\bigl[e(r^{2}+a^{2})-aL\bigr]}{\Delta},
  \end{aligned}
  \label{eq:mino}
\end{equation}
while $(\mathrm{d}r/\mathrm{d}\lambda)^{2}=r^{4}R-\Delta Q$. For a nearly equatorial orbit, $Q=O(\iota^{2})$. To first order in $\iota$, the radial motion is the equatorial one and the polar motion is harmonic,
\begin{equation}
  z=\sin\iota\,\sin(\Upsilon_{\theta}\lambda+\chi_{0}),
  \qquad
  \Upsilon_{\theta}^{2}=L^{2}+a^{2}(1-e^{2})+O(Q),
  \label{eq:upstheta}
\end{equation}
with $\sin\iota=\sqrt{Q}/\Upsilon_{\theta}$; integrations of inclined geodesics confirm $\Upsilon_{\theta}$ with residuals that fall in proportion to $Q$. Over a closure period the orbit spends the Mino time $\Lambda=\int_{0}^{T}\mathrm{d}t/(r^{2}\dot t)$ and accumulates the azimuth $\Phi$ of \eqref{eq:phitot}, so the polar and azimuthal frequencies \cite{Schmidt2002,DrascoHughes2004} and their difference are
\begin{equation}
  f_{\theta}=\frac{\Upsilon_{\theta}\Lambda}{2\pi T},
  \qquad
  f_{\varphi}=\frac{\Phi}{2\pi T},
  \qquad
  f_{\rm nod}\equiv f_{\varphi}-f_{\theta},
  \label{eq:fnod}
\end{equation}
$f_{\rm nod}$ being the mean nodal precession frequency about the spin axis.

\begin{figure*}[!tp]\centering
\includegraphics[width=\linewidth]{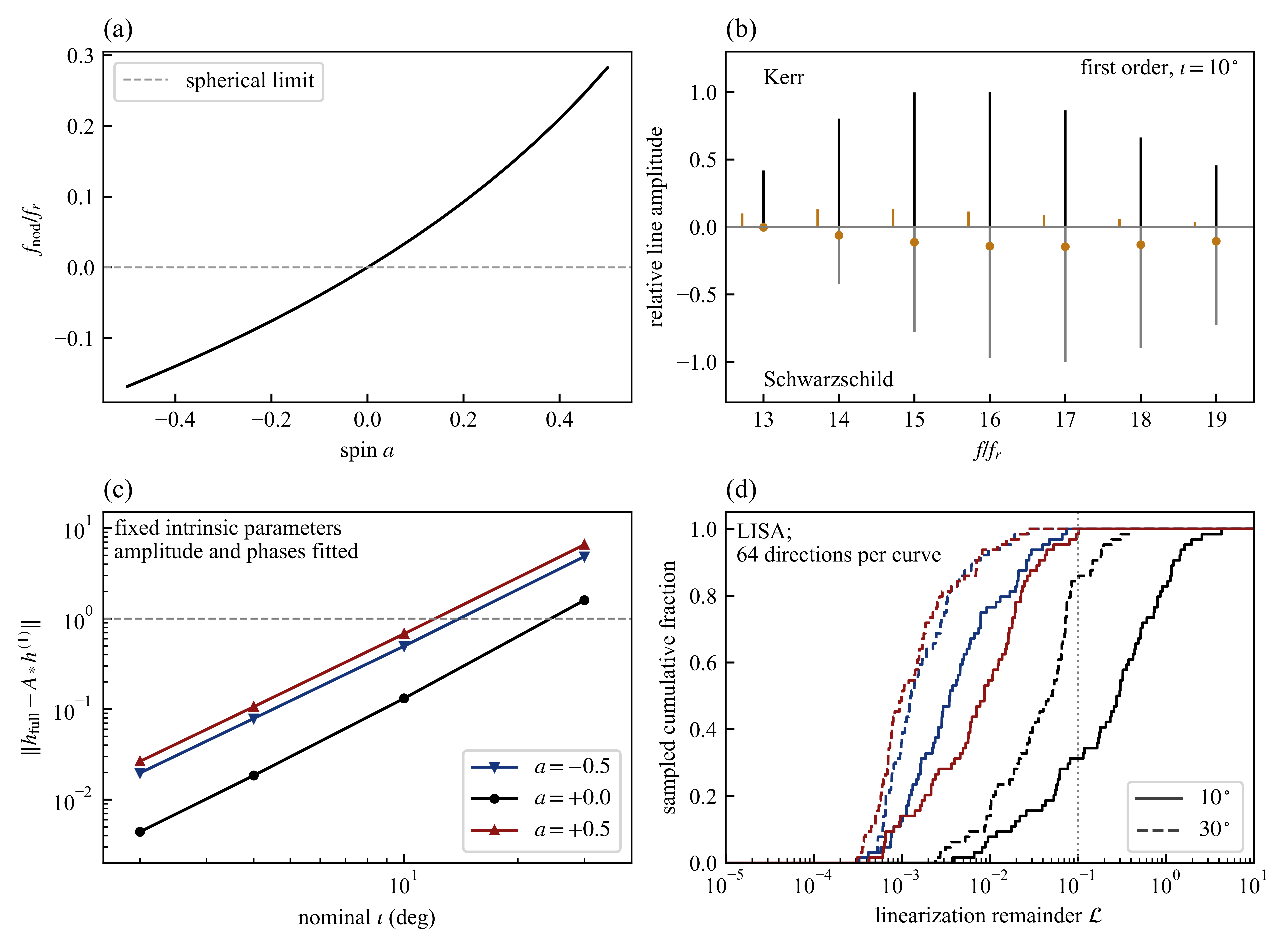}
\caption{Inclined extension. (a) The near-equatorial nodal frequency along the
$(1,2,0)$ family. (b) First-order sidebands at nominal $10^\circ$, with Schwarzschild
shown below the axis for comparison. (c) Full-geodesic versus first-order waveform
residuals after amplitude and phase fitting, at fixed intrinsic parameters and over
the equatorial $T_{\rm coh}$. The dashed line marks a unit residual.
(d) Cumulative fraction of 64 sampled unit-Fisher directions with nonlinear
remainder below $\mathcal{L}$, evaluated with LISA noise and the regular tilt
coordinates. Colors denote the same spins as in (c); solid and dashed curves
give $10^\circ$ and $30^\circ$. The dotted line marks $\mathcal{L}=0.1$ as a
reference tolerance. }
\label{fig:inclined-audit}\end{figure*}

In a static spherically symmetric spacetime the same reduction, with $\mathrm{d}\lambda=\mathrm{d}\tau/r^{2}$ and $K$ the squared total angular momentum, gives $(\mathrm{d}z/\mathrm{d}\lambda)^{2}=K(1-z^{2})-L_{z}^{2}$ and $\mathrm{d}\varphi/\mathrm{d}\lambda=L_{z}/(1-z^{2})$. Neither involves $r$: the particle moves in a fixed plane. With the positive-$L_z$ convention used here, $\varphi$ advances by $2\pi$ per polar period. Hence
\begin{equation}
  f_{\theta}=f_{\varphi}
  \qquad (L_z>0),
  \label{eq:sphthm}
\end{equation}
independently of the radial metric function and eccentricity. For negative $L_z$, the corresponding relation is $f_\theta=|f_\varphi|$; the exactly polar case requires care with the azimuthal coordinate. The plane is fixed by angular-momentum conservation. Full integrations of inclined Schwarzschild geodesics at $\iota=20^{\circ}$ and $60^{\circ}$ give node advances below $2\times10^{-9}$ rad per polar period, the level of the integration error. In Kerr the last term of \eqref{eq:mino} couples the azimuth to the radius and $\Upsilon_{\theta}\neq L$, so the plane precesses. For the $(1,2,0)$ orbits at $\varepsilon=0.5$, $f_{\rm nod}=+0.283\,f_{r}$ at $a=+0.5$ and $-0.168\,f_{r}$ at $a=-0.5$, with slope $0.42$ at $a=0$ (figure~\ref{fig:inclined-audit}(a)).

The precession has a transparent multipolar meaning. For circular orbits, inserting $e$ and $L$ of \eqref{eq:BPT} into \eqref{eq:upstheta} and using
$\Upsilon_{\varphi}=r^{2}u^{\varphi}$,
\begin{equation}
  \frac{\Omega_{\theta}^{2}}{\Omega_{\varphi}^{2}}
  =W_{\theta}(r,a)\equiv1-\frac{4a}{r^{3/2}}+\frac{3a^{2}}{r^{2}},
  \label{eq:Wtheta}
\end{equation}
the vertical counterpart of $W$ in \eqref{eq:W} \cite{AbramowiczKluzniak2001}. With $v=(M\Omega_{\varphi})^{1/3}$, so that $r^{-3/2}=v^{3}/(1-av^{3})$,
\begin{equation}
  \begin{aligned}
    1-\frac{\Omega_{\theta}}{\Omega_{\varphi}}
  &=2a\,v^{3}-\tfrac{3}{2}a^{2}v^{4}+4a^{2}v^{6}+O(v^{7})
   \\
    &=2\frac{S_{1}}{M^{2}}\,v^{3}+\frac{3}{2}\frac{M_{2}}{M^{3}}\,v^{4}+\dots ,
  \end{aligned}
  \label{eq:ryan}
\end{equation}
the leading term being the Lense--Thirring precession of the spin dipole $S_{1}=aM^{2}$ and the next the precession driven by the mass quadrupole, which Kerr fixes at $M_2=-S_1^2/M$ \cite{Ryan1995}. This identifies the Kerr multipole contributions to the precession. The Kerr relation is imposed in our model, so the present calculation is not an independent test of that relation. Such a test would require an independently variable quadrupole and a corresponding inference analysis. Under spherical symmetry $S_1=M_2=0$ and these contributions vanish.

The precession is visible in the waveform as a splitting of the comb. For an inclined orbit the components $h^{xz}$ and $h^{yz}$ of \eqref{eq:quad} no longer vanish. To first order in $\iota$, with $z_{\rm c}=r\cos\theta$ and $\psi=\Upsilon_{\theta}\lambda+\chi_0$, which advances as $2\pi f_{\theta}t$ plus a function of period $T$,
\begin{equation}
  (x+\mathrm{i}y)\,z_{\rm c}
  =\frac{\sin\iota}{2\mathrm{i}}\,r^{2}\Bigl[e^{\mathrm{i}(\varphi+\psi)}
  -e^{\mathrm{i}(\varphi-\psi)}\Bigr].
  \label{eq:sidefam}
\end{equation}
The first family rotates with the orbit, its phase advancing at $f_{\varphi}+f_{\theta}\simeq2f_{\varphi}$, and radiates in the high harmonics where the comb itself is loud. The phase of the second drifts only at the nodal rate, so it radiates in the low harmonics of the radial motion and carries about $10^{-4}$ of the satellite energy-flux weight along the chosen line of sight. The lines of the first family lie at $kf_{r}+f_{\varphi}+f_{\theta}=(k+2+2q)f_{r}-f_{\rm nod}$. This family is shifted by $-f_{\rm nod}$ relative to the $m=+2$ harmonic family of the equatorial waveform. It accounts for more than $99.99\%$ of the line-of-sight satellite energy-flux weight and of the noise-weighted squared-amplitude sum in the tested viewing directions. Projected with \eqref{eq:hTT}, the satellites carry $\rho_{\rm sat}\simeq\kappa\,\rho\sin\iota$, with $\kappa=0.71$--$0.75$ at $a=+0.5$ and $0.92$--$0.97$ at $a=-0.5$ across the three detectors. For the chosen positive-$L_z$ convention, spherical symmetry gives coincident polar and azimuthal frequencies, while Kerr nodal precession displaces the first-order sidebands (figure~\ref{fig:inclined-audit}b). The ratio $f_{\rm nod}/f_r$ is independent of an overall mass rescaling for a fixed dimensionless orbit, but it still depends on the dimensionless orbital parameters. Resolving a line separation on the scale $1/T$ and measuring its parameters are distinct questions; both its amplitude and the parameter correlations enter the latter.

To assess the range of the small-inclination approximation, we compare it with full Kerr geodesics. The polar-frequency averages are obtained from the separated radial and polar motions \cite{DrascoHughes2004,Schmidt2002,FujitaHikida2009}. We set $Q=[L_{\rm eq}^2+a^2(1-e_{\rm eq}^2)]\sin^2\iota$ and solve for the energy and $L_z$ so that the torus-averaged coordinate radial period and azimuthal advance per radial cycle match the equatorial baseline.  Here $\iota$ is a nominal small-angle parameter; at finite inclination it need not equal the geometric polar turning angle. At nominal $30^\circ$ that angle is about $29.40^\circ$ for $a=0.5$ and $30.40^\circ$ for $a=-0.5$.

We then integrate the full geodesic equations in Mino time and use analytic Cartesian velocities and accelerations to evaluate the same quadrupole prescription as in the first-order waveform. This comparison tests the inclination expansion. Both polarizations are compared over the equatorial $T_{\rm coh}$, with the same LISA noise, source scale, and viewing direction as above. Spin, the matched orbit, frequency scale, and nominal inclination are held fixed; the amplitude and the radial, azimuthal, and polar initial phases are fitted locally. The resulting residual norm is denoted by $d_{\rm inc}$. The results are summarized in table~\ref{tab:inclination-check}.
\begin{table*}[!tp]
\centering
\caption{Full-geodesic checks for the matched-period family at
$M=10^6M_\odot$, $\mu/M=10^{-5}$, and $D_L=200$~Mpc.
The nodal-frequency correction is relative to the first-order value.
$\Delta\Phi_\theta=2\pi(f_\theta^{\rm full}-f_\theta^{(1)})T_{\rm coh}$
is the unrefitted secular polar-phase drift from the mean frequencies;
it excludes bounded periodic phase terms. The last two columns use the
finite-window waveforms after amplitude
and phase fitting, at fixed intrinsic parameters. }
\label{tab:inclination-check}
\small
\begin{tabular}{rrrrrr}\hline\hline
$a$ & nominal $\iota$ & $\delta f_{\rm nod}/f_{\rm nod}^{(1)}$
& $|\Delta\Phi_\theta|$ (rad) & $1-\mathcal M$ & $d_{\rm inc}$\\\hline
$+0.5$ & $10^\circ$ & $-0.733\%$ & $0.233$ & $6.20\times10^{-4}$ & $0.679$\\
$+0.5$ & $30^\circ$ & $-6.057\%$ & $1.923$ & $0.0621$ & $6.560$\\
$-0.5$ & $10^\circ$ & $+0.542\%$ & $0.115$ & $3.76\times10^{-4}$ & $0.497$\\
$-0.5$ & $30^\circ$ & $+5.077\%$ & $1.076$ & $0.0389$ & $4.863$\\\hline\hline
\end{tabular}
\end{table*}

The frequency quadrature is stable under an increase from 256 to 512 points. For the waveform comparison at $10^\circ$ and $30^\circ$, a joint refinement of the time step, periodic interpolation grid, and orbit integrator tolerance changes the mismatch by less than $4\times10^{-6}$ relatively. An independent integration of regular radial and polar phase equations reproduces these mismatches within $5\times10^{-6}$ relatively at the same fitted phases. A 10\% Tukey taper and new phase fit change it by at most 6.5\%, without changing the trend. The $Q=0$ limit recovers the equatorial waveform, and the full $a=0$ waveforms agree with rigid rotations of the equatorial orbit to better than $8\times10^{-8}$ in relative time-domain norm.

At $2^\circ$ and $4^\circ$, the original spectral check gives a leading satellite amplitude correction of about $0.17\sin^2\iota$. The full-waveform tests show why this amplitude estimate alone is insufficient at larger inclinations. For $a=\pm0.5$, $d_{\rm inc}$ is below unity at $10^\circ$ for the stated source and observation, but exceeds it at $30^\circ$ even after amplitude and phase fitting (figure~\ref{fig:inclined-audit}(c)).  Refitting intrinsic parameters can reduce these residuals while shifting the inferred parameters. We test this directly below.

The formal spin errors of the first-order waveform over $T_{\rm coh}$ are given in table~\ref{tab:fisher}. We use eight free coordinates, $(\ln A,\eta_0,\ln f_r,\psi_0,u,v,a,\varepsilon)$, where $\eta_0$ is the radial phase in cycles and $u=\sin\iota\cos\chi_0$, $v=\sin\iota\sin\chi_0$ describe the tilt. These coordinates remain regular at zero inclination, so the equatorial column also allows small tilts. At nonzero inclination they give the same local $\sigma_a$ as $(\chi_0,\ln\sin\iota)$, to better than $10^{-6}$ relatively in the numerical checks. The reference phases are $\eta_0=0$, $\psi_0=0.3$, and $\chi_0=0.7$ rad. The source scale and viewing direction remain fixed as above, and the frequency scale is free independently of the amplitude. Here $\psi_0$ is an azimuthal phase, not a polarization-basis angle.
\begin{table*}[!tp]
\centering
\caption{Formal spin errors $\sigma_a$ for the first-order $(1,2,0)$ family.
  All columns allow eight parameters, including the regular tilt coordinates
  $(u,v)$ at zero inclination; $\rho_{\rm LISA}$ is the equatorial signal norm.
  The source scale and viewing direction are those of
  table~\ref{tab:inclination-check}, with the reference Fourier phases stated
  in the text. The network adds the three independent-noise Fisher matrices.
  The values are local Fisher scales within the first-order waveform model; waveform-model errors and finite-displacement effects are assessed separately in the text and figure~\ref{fig:inclined-audit}(d).}
  \label{tab:fisher}
\small
\begin{tabular}{rcccccccc}
  \hline\hline
   & & & equatorial & \multicolumn{2}{c}{$\iota=10^{\circ}$}
   & \multicolumn{3}{c}{$\iota=30^{\circ}$}\\
  $a$ & $T_{\rm coh}$ (d) & $\rho_{\rm LISA}$ & LISA & LISA & Taiji & LISA & Taiji
      & network\\
  \hline
  $-0.5$ & $0.86$ & $18.4$ & $4.42$ & $0.0343$ & $0.0186$ & $0.0124$ & $0.00672$ & $0.00574$\\
  $\phantom{+}0.0$ & $0.60$ & $19.6$ & $2.46$ & $0.0481$ & $0.0248$ & $0.0127$ & $0.00653$ & $0.00557$\\
  $+0.5$ & $0.36$ & $19.4$ & $1.00$ & $0.0154$ & $0.00762$ & $0.00557$ & $0.00275$ & $0.00231$\\
  \hline\hline
  \end{tabular}
\end{table*}

We independently evaluate the noise-weighted Fourier derivatives and invert them by singular-value decomposition after scaling each derivative to unit norm. For the six $10^\circ$ and $30^\circ$ cases, halving the difference steps, halving the time step, and doubling the phase grid or Fourier padding change $\sigma_a$ by less than $1.6\times10^{-6}$ relatively across the three detectors and their network. The calculation uses rectangular windows rounded down to 4~s sampling intervals. A 10\% Tukey taper changes the errors by up to 19\%.

We therefore check the local linearization within the same first-order family \cite{Vallisneri2008}. With $\vartheta$ denoting the eight coordinates above, we compute
\begin{equation}
  \begin{gathered}
    \mathcal{L}(\delta\vartheta)=\frac12
 \left\|h^{(1)}(\vartheta+\delta\vartheta)-h^{(1)}(\vartheta)
       -\delta\vartheta^i\partial_i h^{(1)}\right\|^2, \\
    \delta\vartheta^i\Gamma_{ij}\delta\vartheta^j=1.
  \end{gathered}
  \label{eq:linearization-check}
\end{equation}
For each case we map 64 uniformly sampled unit-sphere directions through a square root of the Fisher covariance. The results in figure~\ref{fig:inclined-audit}(d) show their cumulative distributions for LISA. The level $\mathcal{L}=0.1$ is a reference tolerance on the nonlinear remainder.  Finite displacements also depend on the chosen coordinates; the regular tilt coordinates avoid an undefined polar phase at zero inclination.

For $a=-0.5$ and $+0.5$, respectively, 64 and 63 of the 64 sampled directions at $10^\circ$ have $\mathcal{L}<0.1$; all 64 do at $30^\circ$. Sixteen additional signed basis directions from the scaled singular-value decomposition reach $\mathcal{L}=0.13$ and $0.18$ at $10^\circ$, so the random samples do not establish a uniform bound. At $a=0$, only 20 of 64 directions at $10^\circ$ and 54 of 64 at $30^\circ$ lie below the reference level. Small formal spin errors therefore need not imply an adequate joint linear approximation. At zero inclination, many displacements leave the allowed parameter domain, consistent with the weak local constraints $\sigma_a\simeq1$--$4.4$.

The errors above condition on the viewing direction. We test this restriction by adding the line-of-sight polar angle $\Theta$ and a polarization-basis angle $\beta$, which rotates $(h_+,h_\times)$ through $2\beta$. The azimuth $\Phi$ remains fixed because its freedom is already included in $\psi_0$. For $a=\pm0.5$, $\iota=10^\circ,30^\circ$, and $\Theta=45^\circ$, freeing both angles increases $\sigma_a$ by less than $0.017\%$ for LISA and the network. The corresponding changes remain below $0.081\%$ in the four additional $\iota=10^\circ$ tests at $\Theta=30^\circ,60^\circ$. These ten-parameter derivative matrices have full rank, and halving the difference steps changes their spin errors by less than $10^{-8}$ relatively.

Changing the actual viewing direction has a larger effect. For example, at $a=+0.5$ and $\iota=10^\circ$, the ten-parameter LISA error decreases from $0.0202$ to $0.0139$ between $\Theta=30^\circ$ and $60^\circ$. The first-order sidebands vanish along the spin axis, where $\sin\Theta=0$. The additional information from inclination therefore requires a suitable projection. These tests retain the scalar noise model for both polarizations; they do not include a directional detector response. At $a=0$, the truncated waveform does not preserve exact finite-rotation equivalence, so numerical full rank cannot establish a physical spin-axis orientation. The recovery tests below retain the original fixed geometry.

The finite-inclination model difference in table~\ref{tab:inclination-check} is distinct from linearization within one waveform family. We test its effect by fitting the full-geodesic quadrupole signals with first-order templates \cite{CutlerVallisneri2007}. The free parameters are$(\ln A,\eta_0,\psi_0,\chi_0,\ln f_r,a,\varepsilon,\ln\sin\iota)$, with the topology, viewing direction, and noise model fixed. The full-geodesic targets start at the phases used for table~\ref{tab:inclination-check}, rather than the Fourier phases chosen for table~\ref{tab:fisher}. Each recovery error is evaluated with its own target phases and finite observation window. The quantity $\Delta a=a_{\rm fit}-a_{\rm input}$ measures the deterministic spin shift at the local fitted solution. For comparison, $\sigma_a^{(1)}$ is the first-order Fisher uncertainty evaluated at the injected parameters. The corresponding local recovery results are given in table~\ref{tab:inclined-recovery}.
\begin{table*}[!tp]
\centering
\caption{Local noiseless recovery of the full-geodesic signals of
table~\ref{tab:inclination-check} with all eight first-order model parameters free.
The last column is the residual norm after the fit. The ratio to the formal Fisher
error measures the scale of the model bias in this restricted experiment. The source scale, viewing direction, and observation time
are those of table~\ref{tab:inclination-check}.}\label{tab:inclined-recovery}
\small
\begin{tabular}{rrrrrr}\hline\hline
$a_{\rm input}$ & nominal $\iota$ & $a_{\rm fit}$ & $\varepsilon_{\rm fit}$
& $\Delta a/\sigma_a^{(1)}$ & $d_{\rm fit}$\\\hline
$+0.5$ & $10^\circ$ & $0.49770$ & $0.49740$ & $-0.149$ & $0.169$\\
$+0.5$ & $30^\circ$ & $0.48052$ & $0.47704$ & $-3.484$ & $1.425$\\
$-0.5$ & $10^\circ$ & $-0.50324$ & $0.50160$ & $-0.094$ & $0.243$\\
$-0.5$ & $30^\circ$ & $-0.52819$ & $0.51407$ & $-2.308$ & $2.195$\\\hline\hline
\end{tabular}
\end{table*}

The fits absorb part of the waveform difference through correlated changes in spin, orbital parameter, and inclination. At nominal $10^\circ$, the spin shifts are below $0.15\sigma_a^{(1)}$ in these examples. At $30^\circ$, they reach approximately $2.3$--$3.5\sigma_a^{(1)}$, and the fitted nominal inclination increases to about $31.87^\circ$ and $32.60^\circ$ for $a=+0.5$ and $-0.5$, respectively. Starting from the input parameters instead of the phase-adjusted solution, while refining the sampling and orbit integration, changes $a_{\rm fit}$ by less than $4\times10^{-8}$. Halving the derivative steps changes the reference spin errors by less than $10^{-5}$ relatively.  The $30^\circ$ results require finite-inclination templates before the formal precision can be interpreted as quantitative spin accuracy.

We repeat the finite-window calculation at $T/T_*=1/8,1/4,1/2,3/4,1$ for $a=\pm0.5$ and nominal inclinations $10^\circ$ and $30^\circ$. Here $T_*=30804$~s for $a=+0.5$ and $74412$~s for $a=-0.5$, obtained by rounding the equatorial coherence estimates to the sampling interval. This reference duration is not an independently established coherence time for the inclined orbit. Fractional windows are also rounded down to the 4~s sampling grid. Each window starts at the same initial phase, uses the same source scale and two-polarization noise-weighted inner product as table~\ref{tab:inclined-recovery}, and is fitted with all eight parameters free. The first-order template Fisher matrix is recalculated for each window, including all parameter correlations. To separate amplitude accumulation from frequency information, we define
\begin{equation}
  \mathcal{S}_a(T)=\rho^{(1)}(T)\sigma_a^{(1)}(T),\qquad
  \mathcal{R}_a(T)=\frac{\sigma_a^{\rm frozen}(T)}{\sigma_a^{(1)}(T)}.
  \label{eq:duration-information}
\end{equation}
Here $\rho^{(1)}$ is the norm of the first-order template at the input parameters. The product $\mathcal{S}_a$ is invariant under a common amplitude rescaling, since $\rho\propto A$ and $\sigma_a\propto A^{-1}$. For the diagnostic error $\sigma_a^{\rm frozen}$, the polar-to-radial frequency ratio $\Upsilon_\theta/\Upsilon_r$ is held fixed in the secular phase factors when differentiating $a$ and $\varepsilon$. The periodic waveform coefficients retain their parameter dependence; the overall radial frequency, amplitude, and nuisance phases remain free. This leaves the reference waveform unchanged and removes only the secular polar-frequency contribution to those derivatives.

\begin{figure*}[!tp]\centering
\includegraphics[width=\linewidth]{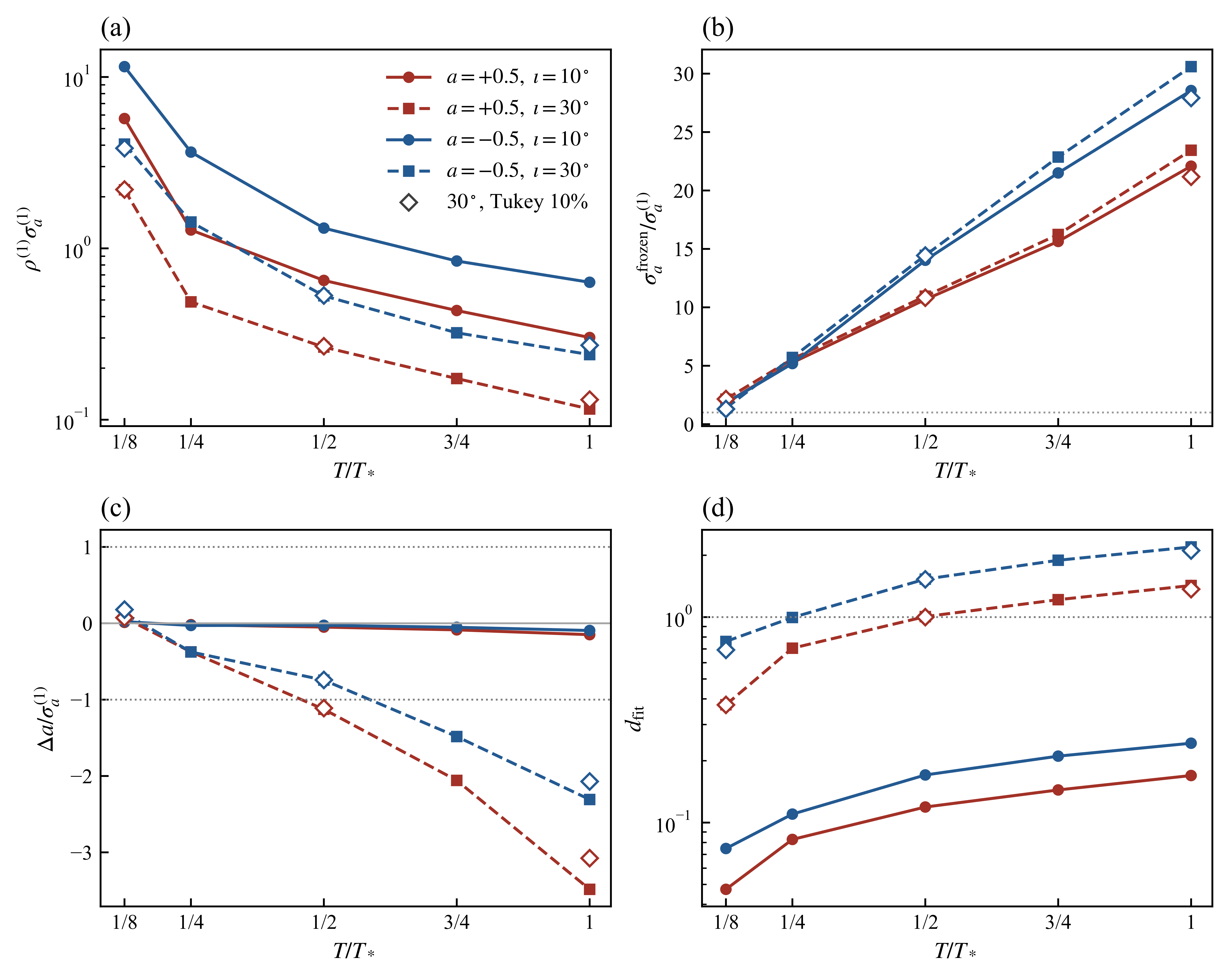}
\caption{Computed dependence on observation duration for the $(1,2,0)$ family,
$\varepsilon=0.5$, $M=10^6M_\odot$, $\mu/M=10^{-5}$, and $D_L=200$~Mpc,
with the viewing direction and LISA PSD used in table~\ref{tab:inclined-recovery}.
The inclinations are nominal parameters of the first-order model.
(a) Amplitude-independent formal spin error $\mathcal{S}_a$.
(b) Increase of that error when the polar-to-radial frequency ratio is
frozen in secular phase derivatives. (c) Spin shift from fitting the full-geodesic
quadrupole signal with first-order templates, divided by the finite-window
first-order Fisher error. (d) Residual norm after fitting all eight parameters.
Filled markers are the 20 calculated rectangular-window cases; segments join
samples. Open diamonds are six 10\% Tukey-window
checks at $30^\circ$. Dotted lines mark $\mathcal{R}_a=1$ in (b), $\Delta a/\sigma_a^{(1)}=\pm1$ in (c), and $d_{\rm fit}=1$ in (d).}
\label{fig:duration-information}
\end{figure*}

The results in figure~\ref{fig:duration-information}(a) show that $\mathcal{S}_a$ decreases by factors of approximately $17$--$19$ between the shortest and longest windows in the four examples. Thus, the formal improvement is not explained by SNR accumulation alone. At $10^\circ$, the spin--$\varepsilon$ correlation decreases from $0.988$ to $0.353$ for $a=+0.5$, and from $0.932$ to $0.171$ for $a=-0.5$. The frozen-ratio penalty grows from about $1.4$--$2.1$ at $T_*/8$ to $22$--$31$ at $T_*$ [panel (b)]. In these windows, $|f_{\rm nod}|T$ increases from $0.63$ to $5.05$ for $a=+0.5$, and from $0.42$ to $3.37$ for $a=-0.5$. These comparisons support the role of accumulated relative phase in weakening the local spin--orbit degeneracy.

The recovery tests give a complementary limitation. At $30^\circ$, the absolute fitted spin shift exceeds the first-order Fisher uncertainty evaluated at the injected parameters. This occurs at the sampled $T=T_*/2$ for $a=+0.5$, and at $T=3T_*/4$ for $a=-0.5$ [panel (c)]. The corresponding longest-window ratios are $3.48$ and $2.31$. At $10^\circ$, the ratios remain below $0.15$ at all five tested durations. The residual norm also grows with duration [panel (d)], but its unit crossing need not coincide with that of the normalized spin bias. The short windows have full-geodesic target norms as low as about $4.6$, and some formal spin errors exceed unity.

For the $30^\circ$ cases at $T/T_*=1/8,1/2,1$, halving the time step, doubling the orbital phase grid and Fourier padding, and tightening the geodesic integration tolerance changes the reference spin errors by less than $1.8\times10^{-5}$ relatively and the fitted spin by less than $2.0\times10^{-5}$. Numerical convergence is distinct from the choice of analysis window: applying a 10\% Tukey taper changes the formal spin errors by up to $17\%$ in these checks. The open diamonds show this sensitivity. At $T=T_*$ the $30^\circ$ ratios become $3.08$ and $2.07$, so the fitted spin shifts remain larger than these reference Fisher uncertainties.

The orbital and spectral calculations therefore provide complementary information. Changing spin affects the conservative dynamics and radiation, while fitting other parameters can absorb part of that change. Inclined motion supplies an additional frequency dependence that is absent in the positive-$L_z$ spherical limit.

\subsection{A relativistic check with adiabatic evolution}
\label{sec:relativistic}

\begin{figure*}[!tp]
 \centering
 \includegraphics[width=\linewidth]{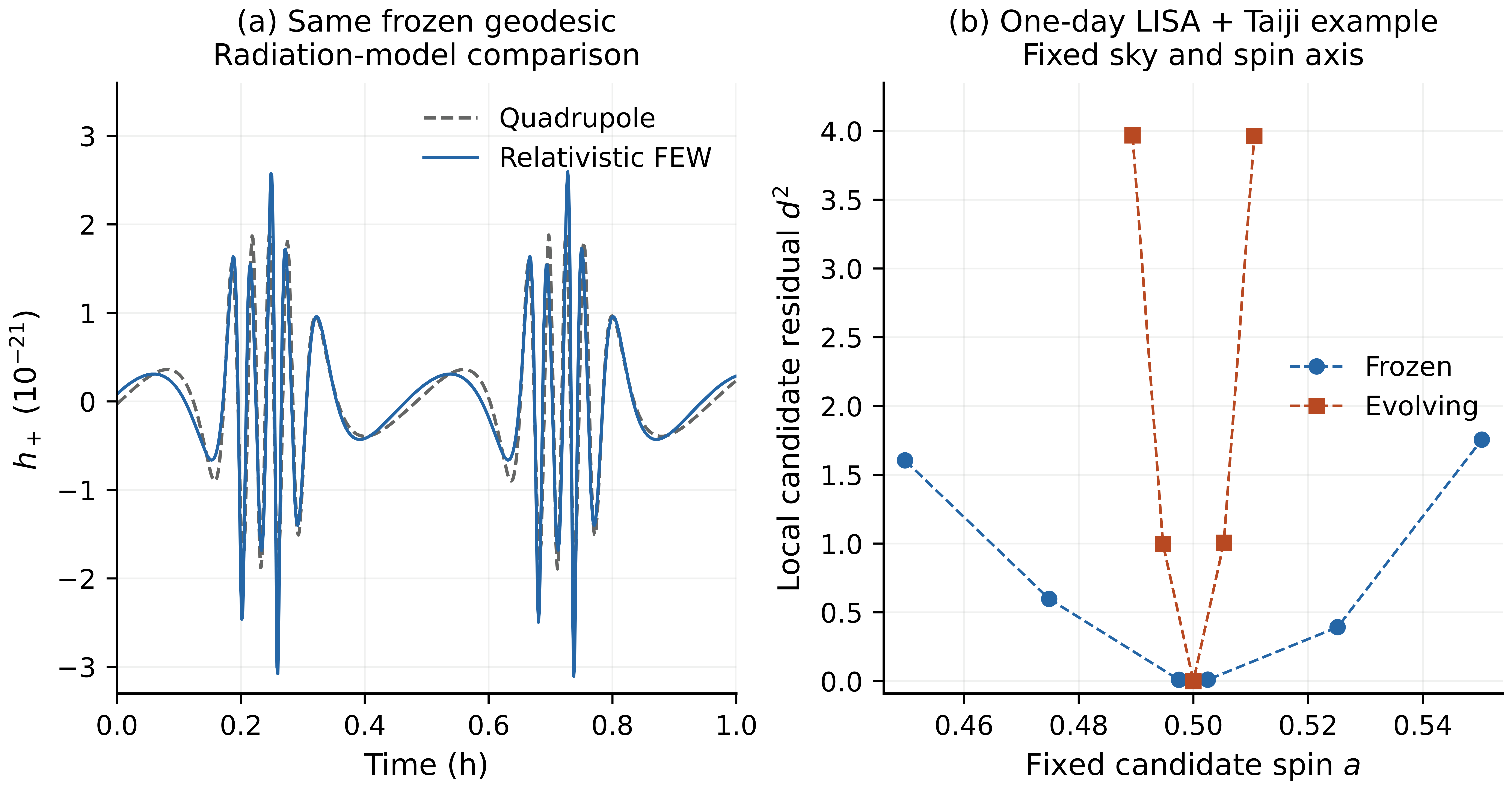}
 \caption{Relativistic radiation and local spin degeneracy for the same initial
 $a=0.5$, $(1,2,0)$ orbit. (a) First-hour frozen plus polarization from the
 quadrupole and FEW models in a common convention, with no fitted alignment or
 normalization. (b) Fixed-spin local candidate residuals for separate frozen
 and evolving FEW injections, using the one-day LISA--Taiji design-orbit example specified
 in the text. Markers are calculated fits, including two smaller offsets for
 the frozen model and the injected zeros; dashed segments only guide the eye.
 Each candidate bounds the true profile minimum from above.  The left panel is a source
 strain; the right includes the TDI response.}
 \label{fig:relativistic-check}
\end{figure*}

We now return to the equatorial $(1,2,0)$ orbit to test how relativistic radiation and orbital evolution affect its observational interpretation. We use the model in FEW \cite{Chua2021,Katz2021,ChapmanBird2025}, following the waveform-and-response approach of Speri et al.~\cite{Speri2026} for a single short-duration example. This is a leading-order adiabatic perturbative model. From the dimensionless turning radii $R_{\rm p,a}=r_{\rm p,a}/M_{\rm geo}$ of the conservative orbit, we set $p=2R_{\rm p}R_{\rm a}/(R_{\rm p}+R_{\rm a})$ and $e_{\rm orb}=(R_{\rm a}-R_{\rm p})/(R_{\rm a}+R_{\rm p})$. The representative $a=0.5$, $(1,2,0)$ orbit at $\varepsilon=0.5$ has $p_0=5.455887565$ and $e_{{\rm orb},0}=0.669340923$. Here $e_{\rm orb}$ is eccentricity, distinct from the specific energy $e$. For this comparison we adopt the FEW mass convention $M_T=m_1+m_2=10^6M_\odot$, $\mu_R=m_1m_2/M_T=10M_\odot$, and $D_L=200$~Mpc; $M_T$ sets the geometric time and radius scales. Thus the component masses are $m_1\simeq999990M_\odot$ and $m_2\simeq10.0001M_\odot$, rather than exactly the central and secondary masses used in the preceding quadrupole examples.

The complex strain is assembled from relativistic amplitudes as
\begin{equation}
  \begin{aligned}
    h_+-\mathrm{i}h_\times&=\frac{\mu_R}{D_L}
 \sum_{\ell mn}{\cal A}_{\ell mn}(a,p,e_{\rm orb})
  \\
    &\quad {}\times{}_{-2}Y_{\ell m}(\vartheta,\varphi)
 e^{-\mathrm{i}(m\Phi_\varphi+n\Phi_r)},
  \end{aligned}
  \label{eq:few-strain}
\end{equation}
in geometric units. For time in seconds, the orbital phases satisfy $\mathrm{d}\Phi_A/\mathrm{d}t=\widehat\Omega_A/(GM_T/c^3)$ for $A=r,\varphi$, where $\widehat\Omega_A$ are dimensionless Kerr fundamental frequencies. The viewing angles $(\vartheta,\varphi)$ are in the source frame; the strain is rotated to the barycentric polarization basis before applying the detector response. FEW supplies the spherical-harmonic amplitudes from Teukolsky solutions and evolves $p,e_{\rm orb}$ with orbit-averaged fluxes to infinity and the horizon. We use its finite $\ell\leq10$, $|n|\leq55$ amplitude table. A frozen control sets $\dot p=\dot e_{\rm orb}=0$ while retaining the initial fundamental frequencies and initial phases. The black hole spin is constant in both models. Over the generated $98400$~s, the evolved elements reach $p=5.397265177$, $e_{\rm orb}=0.665851864$; the trajectory remains within the amplitude domain at all saved integration nodes. Exact closure therefore labels the initial reference orbit, not the evolving trajectory.

In figure~\ref{fig:relativistic-check}(a), we compare frozen quadrupole and FEW strains at the same dimensionless orbit, time and strain normalization, and viewing geometry, after conversion to a common polarization convention. No phase or amplitude fit is applied. Their relative complex time-domain $L^2$ difference over the generated interval, normalized by the FEW norm, is $0.411$. An independent \texttt{pybhpt} Teukolsky calculation \cite{pybhpt,Nasipak2026Metric} gives $\|h_{\rm direct}-h_{\rm FEW}\|_2/\|h_{\rm direct}\|_2=5.1\times10^{-3}$ for this orbit within the same finite spherical-mode range.

We project the FEW polarizations separately onto the numerical design orbits of LISA and Taiji to form second-generation time-delay-interferometry (TDI) $A,E$ responses \cite{KatzResponse2022,Du2026Triangle}. We use the ESA LISA orbit series distributed with \texttt{fastlisaresponse} and the Taiji series distributed with Triangle. For the selected network geometry, the Taiji position vectors are rigidly rotated about the ecliptic normal so that its initial centroid longitude leads LISA by $40^\circ$, while its light-travel times are retained. The two series are then evolved on a common relative time coordinate, without assigning a shared absolute mission epoch. In solar-system barycentric coordinates the source and spin-axis angles are $(\theta_S,\phi_S,\theta_K,\phi_K)=(\pi/2,0,\pi/4,\pi)$, and $(\Phi_{\varphi,0},\Phi_{r,0})=(-3\pi/4,\pi)$. The corresponding source-frame angles in eq.~\eqref{eq:few-strain} are
$(\vartheta,\varphi)=(\pi/4,-\pi/2)$. We sample every $5$~s, remove $6000$~s from each end, and analyze the remaining day with a 10\% Tukey taper in the $0.1$--$20$~mHz band. The four-channel inner product is
\begin{equation}
 (u|v)_{\rm net}=4\,\mathrm{Re}\int_{f_{\min}}^{f_{\max}}
 \widetilde{\boldsymbol u}^{\dagger}(f)\,
 {\boldsymbol C}^{-1}(f)\,\widetilde{\boldsymbol v}(f)\,\mathrm{d}f,
 \label{eq:network-inner}
\end{equation}
where the channel order is $(A_{\rm LISA},E_{\rm LISA},A_{\rm Taiji},E_{\rm Taiji})$. The block-diagonal matrix $\boldsymbol C$ retains the unequal-arm complex $A,E$ noise cross-spectral densities within each detector, calculated with the Triangle simulator \cite{Du2026Triangle}, evaluated at the midpoint $t=49200$~s, with independent instrument noises between constellations. The response varies in time, whereas this noise matrix is held fixed. The LISA and Taiji design values are respectively $2.5$ and $3$~Gm for the nominal arm length and $15$ and $8$~pm$/\sqrt{\mathrm{Hz}}$ for optical metrology noise; both use acceleration noise $3\times10^{-15}$~m\,s$^{-2}/\sqrt{\mathrm{Hz}}$. The frequency dependences of both noises follow eqs.~(3) and (4) in ref.~\cite{Du2026Triangle}. No Galactic foreground is included. The frozen and evolving network SNRs are $109.65$ and $113.84$; the different response, noise, and duration prevent direct comparison with table~\ref{tab:snr}. At each candidate spin we minimize the residual locally,
\begin{equation}
 d^2(a;\boldsymbol\lambda,\alpha)
   =(s-\alpha h(a,\boldsymbol\lambda)|s-\alpha h(a,\boldsymbol\lambda))_{\rm net},
 \label{eq:network-profile}
\end{equation}
over $\boldsymbol\lambda=(p_0,e_{{\rm orb},0},\ln M_T, \Phi_{\varphi,0},\Phi_{r,0})$ and one common positive amplitude $\alpha$; $\ln\mu_R$ is also free for the evolving model. Sky position and spin-axis orientation are held fixed. No rational-frequency-ratio constraint is imposed on the templates. Each model fits its own noiseless injection, so this tests local degeneracy rather than cross-model parameter bias. The formal Fisher uncertainties evaluated at the injected parameters are $\sigma_a^{\rm fr}=0.02515$ and $\sigma_a^{\rm ev}=0.005308$. At offsets $a-a_0=\pm\sigma_a^{\rm ev}$, the evolving fits yield $d^2=0.996,1.006$, and at $\pm2\sigma_a^{\rm ev}$ they yield $3.968,3.964$. The frozen fits instead give $d^2=0.598,0.392$ at $\pm\sigma_a^{\rm fr}$: finite parameter displacements retain more degeneracy than the tangent approximation predicts. Evolution adds sensitivity to the changing orbital frequencies, which cannot be characterized by matching their initial values alone. The local fixed-spin fits indicate weaker spin degeneracy with adiabatic evolution in this example, even when the reduced mass is free.

At the frozen-model candidates with $a=a_0-\sigma_a^{\rm fr}$ and $a=a_0+\sigma_a^{\rm fr}$, waveforms assembled from directly computed Teukolsky (\texttt{pybhpt}) amplitudes differ from FEW waveforms by network noise-weighted norms of $1.05$ and $0.87$, respectively. The orbital parameters, masses, and physical phases are held at the FEW-fitted values, with no additional amplitude fit. These differences are comparable to the fitted residual norms. Waveform systematics therefore still matter at this SNR.

\section{Conclusions}
\label{sec:conclusions}

We have studied how black hole spin modifies equatorial periodic orbits in Kerr spacetime and their semi-relativistic quadrupole gravitational-wave signatures. Because the bound angular-momentum window shifts with spin, geometric and spectral trends depend on the comparison condition held fixed: for the $(1,2,0)$ families, increasing the signed spin from $-0.5$ to $+0.5$ contracts the apastron at fixed fractional angular-momentum coordinate $\varepsilon=0.5$ but expands it at fixed specific energy $e=0.97$, whereas the periastron contracts in both sequences. Accordingly, the peak frequency of the projected plus-polarized strain spectrum shifts mainly through the shorter closure period in the first comparison and through the peak harmonic index in the second.

The parameter-estimation analysis shows that a visible spin dependence at fixed orbital labels does not by itself imply an independent spin constraint. For the equatorial $(1,2,0)$ family, adjusting the mass and orbital parameter allows Schwarzschild templates to approximate the Kerr signals closely within the quadrupole model; finite-window fits with physical phase parameters retain this behavior, yielding LISA-weighted residuals well below the unit-residual benchmark.

The first-order inclined extension introduces nodal precession and sidebands that can weaken the local spin--orbit degeneracy when visible in the chosen projection. The first-order Fisher uncertainties quantify this additional information, but local linearization tests find appreciable nonlinear remainders in some cases, especially at zero spin. Comparisons with quadrupole waveforms from full inclined geodesics expose a separate limitation: finite-inclination frequency corrections accumulate secular phase differences that satellite-amplitude estimates alone cannot assess. At fixed viewing geometry, we fit these signals with templates expanded to first order in inclination, allowing all eight template parameters to vary. With $\sigma_a^{(1)}$ denoting the first-order Fisher uncertainty evaluated at the injected parameters, absolute spin shifts remain below $0.15\sigma_a^{(1)}$ at a nominal inclination of $10^\circ$ but reach $2.3$--$3.5\sigma_a^{(1)}$ at $30^\circ$ over the longest tested windows. Across the tested duration range, relative-phase accumulation strengthens the formal frequency information while the fitted spin shifts grow relative to the shrinking first-order Fisher uncertainties. Over the longest tested windows, the $30^\circ$ shifts remain larger than these uncertainties under a 10\% Tukey taper. Quantitative use of inclination-induced sidebands therefore requires finite-inclination waveform models as well as control of the statistical approximation.

The relativistic equatorial benchmark supplies a complementary check. At the same initial orbit, the FEW waveform differs appreciably from the quadrupole strain. In the one-day LISA--Taiji time-delay-interferometry test with the specified design-orbit geometry, local fits at fixed spin indicate weaker spin degeneracy with adiabatic evolution, even when the reduced mass is free. The changing orbital frequencies supply information beyond their initial values.

The conservative geodesic survey includes multiple periodic-orbit topologies, while the detailed waveform and parameter-recovery tests focus on the equatorial $(1,2,0)$ family and its inclined extension. The conservative waveforms use a semi-relativistic quadrupole prescription, and the local quadrupole timescales are not integrated inspiral lifetimes. The FEW benchmark covers one equatorial configuration and does not validate the inclined model; its fixed viewing geometry, specified design-orbit network, instrument-only noise, and local fits limit its observational interpretation. Moreover, at the tested frozen-model fits, differences between FEW waveforms and those assembled from direct Teukolsky amplitudes remain comparable to the fitted residuals. Extending the waveform and inference tests to other orbital families, performing broader parameter recovery, and controlling post-adiabatic and waveform-interpolation errors are therefore required before making quantitative claims about unbiased spin measurements.

\section*{Acknowledgements}
This work is supported by the National Natural Science Foundation of China (Grant No. 12505060, 12175027 and 11875010), Fapesq-PB of Brazil, the Fund Project of Chongqing Normal University (Grant Number: 24XLB033), Chongqing Natural Science Foundation General Program (Grant No. CSTB2025NSCQ-GPX1019), and Science and Technology Research Project of Chongqing Municipal Education Commission (Grant Number: KJQN202500563).

\end{document}